\documentclass[a4paper,11pt]{article}
\usepackage{jheppub}

\usepackage[T1]{fontenc}
\usepackage{lmodern}
\usepackage{amssymb,amsmath,amsfonts,amsthm,mathtools,bm}
\usepackage{enumitem}
\usepackage{booktabs,array,longtable}
\usepackage{xcolor}
\usepackage{tikz}
\usepackage{graphicx}
\usepackage{placeins}
\usetikzlibrary{arrows.meta,positioning,calc,patterns,decorations.pathmorphing,shapes.geometric,fit}

\theoremstyle{plain}
\newtheorem{thm}{Theorem}[section]
\newtheorem{prop}[thm]{Proposition}
\newtheorem{lem}[thm]{Lemma}
\newtheorem{cor}[thm]{Corollary}
\newtheorem{conj}[thm]{Conjecture}
\newtheorem{mainthm}{Theorem}

\theoremstyle{definition}
\newtheorem{defn}[thm]{Definition}
\newtheorem{hyp}{Hypothesis}

\newtheorem{rem}[thm]{Remark}

\newtheorem{prob}{Open problem}

\newcommand{\tagE}{\textcolor{green!45!black}{\textsf{[E]}}}
\newcommand{\tagN}{\textcolor{blue!65!black}{\textsf{[N]}}}
\newcommand{\tagC}{\textcolor{red!65!black}{\textsf{[C]}}}

\newcommand{\cA}{\mathcal A}
\newcommand{\cB}{\mathcal B}

\newcommand{\cH}{\mathcal H}

\newcommand{\cM}{\mathcal M}
\newcommand{\cN}{\mathcal N}
\newcommand{\cX}{\mathcal X}
\newcommand{\cY}{\mathcal Y}
\newcommand{\cD}{\mathcal D}
\newcommand{\C}{\mathbb C}
\newcommand{\R}{\mathbb R}

\newcommand{\ip}[2]{\langle #1,#2\rangle}

\newcommand{\Z}{\mathbb Z}

\newcommand{\cC}{\mathcal C}
\newcommand{\cF}{\mathfrak F}

\newcommand{\cE}{\mathcal E}
\newcommand{\sF}{F_{\mathrm{MI}}}\newcommand{\sS}{s_{\mathrm{MI}}}
\newcommand{\vNt}{\mathbin{\bar\otimes}}
\title{\boldmath Higher-Dimensional Entropic Theorems from Modular Theory: Null Cuts, the Light Cone, and the Fixed-Point Values of the $F$- and $a$-Functions}

\author[a,b]{R.~C.~Rashkov}
\affiliation[a]{Department of Physics, Sofia University,\\
5 J.~Bourchier Blvd., 1164 Sofia, Bulgaria}
\affiliation[b]{ITP, Vienna University of Technology,\\
Wiedner Hauptstr.~8--10, 1040 Vienna, Austria}
\emailAdd{rash@phys.uni-sofia.bg}
\emailAdd{rash@hep.itp.tuwien.ac.at}

\abstract{
We determine which parts of the modular-theoretic account of the
entropic $c$-theorem in a companion paper extend to $d\ge3$, where the
entropic $F$- and $a$-theorems live. The operator-algebraic part extends
to every dimension: uniform null translates of any cut of the null plane
form a half-sided modular inclusion, and vacuum mutual information is
convex under these translations, with derivative given by a minimal null
energy, under the same finite-energy hypothesis as in $d=2$. The
geometry does not extend: in $d\ge3$ the edge of a diamond on a light
cone is a connected sphere, no translation moves an open sector of it,
and concentric balls do not form a half-sided modular inclusion, even in
a conformal theory. The strong-subadditivity step of the Casini--Huerta
argument holds rigorously for deformations of a light-cone cut in
disjoint angular sectors. We show that the Casini--Huerta construction
is a sorting network on the lattice of light-cone cuts: for a
submodular, Lorentz-invariant functional continuous at round cuts, the
value on round spheres is concave in the area, which gives the entropic
$c$-, $F$- and $a$-theorems for $d=2,3,4$ and constrains only a
subleading coefficient for $d\ge5$. A monotone perturbation of the
boosted spheres removes all crossings, so strong subadditivity is needed
only for sector-separated pairs; the remaining input is that the sector
fluxes be second differences of a functional continuous at round cuts.
We test the conclusions in holographic flows in $d=3,4$ and determine
the shell constant of the free scalar numerically. For fixed points, the
finite-index bound $0\le I_A-I_B\le2\log[A:B]$ holds in every dimension,
so the logarithmic coefficient in even $d$ is a finite-index invariant,
while in odd $d$ the universal constant shifts by at most $\log[A:B]$,
and by $\frac12\log|G|$ for orbifolds.
}


\begin{document}
\maketitle
\flushbottom

\section{Introduction}
\label{sec:intro}

\subsection{The entropic theorems}

Irreversibility of the renormalisation group is expressed by a quantity
that decreases from the ultraviolet to the infrared fixed point: the
central charge $c$ in $d=2$~\cite{Zamolodchikov:1986}, the constant term
$F=-\log|Z_{S^3}|$ of the three-sphere free energy in
$d=3$~\cite{Jafferis:2011,KPS:2011}, and the coefficient $a$ of the Euler
anomaly in $d=4$~\cite{Cardy:1988,Komargodski:2011vj}. For a conformal
field theory these are the universal terms in the vacuum entanglement
entropy of a ball~\cite{Casini:2011cmp,Solodukhin:2008}.

Each has an entropic proof. Casini and Huerta proved the $c$-theorem from
strong subadditivity (SSA) and Lorentz invariance applied to boosted
intervals~\cite{Casini:2004bjb,Casini:2007jz}. They then proved in $d=3$
that the entropy $S(R)$ of a circle is concave, so that
$\cF(R)=RS'(R)-S(R)$ is non-increasing, by applying SSA to many boosted
circles on a common light cone~\cite{Casini:2012pa}. Casini, Huerta,
Myers and Yale recast this argument with mutual information as the
regulator and isolated the properties of the regulated entropies that it
needs~\cite{CHMY:2015}. Casini, Test\'e and Torroba extended it to the
$a$-theorem in $d=4$, using in addition the Markov property of the
conformal vacuum on the light cone~\cite{Casini:2016ifg,CTT:null}. These
proofs are formal, because the entropies are divergent. In $d=2$,
Kudler-Flam made the argument rigorous with the mutual information of
wedges and probe diamonds~\cite{KudlerFlam:2026}.

\subsection{Aim of this paper}

The companion paper~\cite{Rashkov:2026a} gives a modular-theoretic account
of the entropic $c$-theorem. Its main ingredients are the
Connes--Radon--Nikodym (CRN) chain rule for increasing differences, the
half-sided modular inclusions of null-translated wedges, a kinematic
derivation of the monotonicity from boost covariance and the nesting of
probe regions, an energy
representation of the $c$-function obtained from the Ceyhan--Faulkner
theorem~\cite{CF:2018}, and a proof that the fixed-point value is the
Virasoro central charge for lattice, framed and related theories. The
aim of the present paper is to determine which of these ingredients
extend to $d\ge3$, where the $F$- and $a$-theorems live, and what can
be proved with them. The short answer is:
\begin{itemize}
\item the operator-algebraic ingredients extend to every dimension, and
give new statements about null cuts of the null plane;
\item the geometric ingredient does not: in $d\ge3$ the edge of a diamond
on a light cone is connected, and its deformations are not implemented by
symmetries off criticality;
\item the strong-subadditivity step of the Casini--Huerta argument has a
rigorous form for sector-separated deformations, and the gap between it
and the Casini--Huerta inequality is located at the crossings of boosted
spheres;
\item the entropic argument itself is a lattice inequality on the light
cone: its conclusion is concavity in the area, which is the $c$-, $F$- or
$a$-theorem according to the dimension, and the crossings can be removed
from it, so that only the sector inequality is needed;
\item the method that determines the fixed-point value in $d=2$ extends to
even $d$, where the universal term is a logarithmic coefficient, and fails
in odd $d$, where it is a constant.
\end{itemize}
We do not obtain an unconditional proof of the $F$- or $a$-theorem. We
obtain a rigorous core valid in every dimension, a lattice form of the
entropic argument in which the only remaining inputs are two explicit
hypotheses on the sector fluxes (Hypotheses~\ref{hyp:potential}
and~\ref{hyp:continuity}), tests of its conclusions, and constraints on
what can be claimed about fixed-point values.

\subsection{Status of the results}
\label{subsec:status}

As in the companion paper, every result carries one of three tags:
\tagE\ \emph{established} (known, possibly restated); \tagN\ \emph{new}
and proved here; \tagC\ \emph{conjectural or conditional}. The main
results are listed in Table~\ref{tab:status}.

\begin{table}[!tp]
\centering\small
\renewcommand{\arraystretch}{1.2}
\begin{tabular}{@{}>{\raggedright\arraybackslash}p{4.4cm}>{\raggedright\arraybackslash}p{7.1cm}>{\raggedright\arraybackslash}p{2.6cm}@{}}
\toprule
Result & Content & Status\\
\midrule
Lemma~\ref{lem:cut}, Prop.~\ref{prop:cut-hsmi} & null-cut regions; uniform translates are half-sided, with geometric modular covariance & \tagN, \tagE{} (Borchers)\\
Thm.~\ref{thm:cut-qnec} & mutual information convex under null translation of any cut; energy representation & \tagN, cond.\ on \ref{hyp:energy}\\
Prop.~\ref{prop:local} & same for non-uniform deformations & \tagN, cond.\ on \ref{hyp:NP}, \ref{hyp:energy}\\
Prop.~\ref{prop:balls} & concentric balls are not half-sided; ball modular flow geometric only at fixed points & \tagN{} / \tagE\\
Lemma~\ref{lem:cone} & cut areas; no translation moves an open sector ($d\ge3$) & \tagN{} (elementary)\\
Lemma~\ref{lem:sector}, Prop.~\ref{prop:sector-flux} & disjoint sectors are spacelike separated; sector flux has Kudler-Flam's properties & \tagN\\
Prop.~\ref{prop:cross}, Rem.~\ref{rem:fd} & boosted spheres cross; the corner step is not implied by increasing differences & \tagN\\
Rem.~\ref{rem:kinematic-sector} & sup--derivative exchange for sector fluxes; no kinematic monotonicity in $d\ge3$ & \tagN\\
Prop.~\ref{prop:degenerate}, \ref{prop:derivative} & the nested-ball flux is $0$; no radial derivative isolates $F$ & \tagN\\
Prop.~\ref{prop:no-expectation} & no vacuum-preserving expectation onto an entangled factor & \tagN{} (elementary)\\
Prop.~\ref{prop:index}, Cor.~\ref{cor:F-index} & finite-index bound in every $d$; log coefficient invariant; $F$ shifts by $\le\log[\cA:\cB]$, by $\frac12\log|G|$ for orbifolds & \tagN{} / \tagE~\cite{CHMP:SS}\\
Rem.~\ref{rem:maxwell} & entropic $a$ differs from the anomaly for Maxwell & \tagE~\cite{CH:Maxwell,CHMP:Maxwell}\\
Lemma~\ref{lem:sorting}, Thms.~\ref{thm:averaging}, \ref{thm:concavity} & sorting on the lattice of cuts; averaging inequality $\Leftrightarrow$ concavity in the area & \tagN\\
Cor.~\ref{cor:dims} & $c$-, $F$-, $a$-theorems in lattice form; only $\delta\mu_{d-4}\ge0$ for $d\ge5$ & \tagE{} (CH, CTT) / \tagN\\
Prop.~\ref{prop:local-val}, Rem.~\ref{rem:markov-sub} & local functionals; why $d=4$ needs the Markov subtraction & \tagN{} / \tagE\\
Thm.~\ref{thm:nocorners}, Cor.~\ref{cor:band} & crossings removed; band-submodularity suffices & \tagN\\
Prop.~\ref{prop:comparator}, Thm.~\ref{thm:flux-entropic} & comparator defect $=$ sector-flux difference; entropic theorems from the fluxes & \tagN, cond.\ on \ref{hyp:potential}, \ref{hyp:continuity}\\
Prop.~\ref{prop:orbifold-flow}, Table~\ref{tab:whichF} & orbifold flows; $\sF$ blind to topological sectors & \tagN{} / \tagE\\
Sec.~\ref{sec:tests} & holographic flows in $d=3,4$; $\sF$ of the free scalar & numerical\\
Prob.~\ref{prob:corner}, \ref{prob:potential}, Conj.~\ref{conj:split-energy-d} & corner step (not needed); potential and continuity; finite split energy in $d\ge3$ & \tagC\\
\bottomrule
\end{tabular}
\caption{Main results and their status.}
\label{tab:status}
\end{table}

\subsection{Main results}

The main results can be stated informally as follows.

\begin{mainthm}[Null cuts in every dimension] \tagN\
For every cut $\gamma$ of the null plane, the uniform null translates of
$\cA(L_\gamma)$ form a half-sided modular inclusion, and its modular group
dilates the translation parameter (Proposition~\ref{prop:cut-hsmi}). Under
the finite-energy hypothesis of the companion paper, the vacuum mutual
information $I(L_{\gamma+c}:Y)$ is convex in $c$, and its derivative is
$-2\pi$ times a minimal null energy reached by a Connes cocycle flow
(Theorem~\ref{thm:cut-qnec}). Under the null-plane hypothesis the same
holds for non-uniform deformations (Proposition~\ref{prop:local}).
\end{mainthm}

\begin{mainthm}[The light cone] \tagN\
Let $d\ge3$. No translation moves an open sector of a cut of a light cone,
and concentric balls do not form a half-sided modular inclusion, even in a
conformal theory (Lemma~\ref{lem:cone}, Proposition~\ref{prop:balls}).
Regions beyond a cut over disjoint angular sectors are spacelike
separated, and the sector flux built from them has the properties used
by Kudler-Flam; for $d=2$ it is his flux functional
(Lemma~\ref{lem:sector}, Proposition~\ref{prop:sector-flux}).
\end{mainthm}

\begin{mainthm}[Crossings] \tagN\
In $d\ge3$, two boosted round spheres of a light cone, neither containing
the other, cross along a $(d-3)$-sphere. The strong-subadditivity
inequality of Casini and Huerta is the limit of the sector inequality as
the gap between the sectors closes. This limit does not follow from
increasing differences (Proposition~\ref{prop:cross},
Remark~\ref{rem:fd}, Open problem~\ref{prob:corner}); by Theorem~G it is
not needed.
\end{mainthm}

\begin{mainthm}[Fixed-point values] \tagN\
For a finite-index subnet $\cB\subset\cA$ in any dimension,
$0\le I_\cA-I_\cB\le2\log[\cA:\cB]$. Consequently the universal
logarithmic coefficient in even $d$ is a finite-index invariant, while in
odd $d$ the universal constant satisfies
$0\le\sF(\cB)-\sF(\cA)\le\log[\cA:\cB]$, with the value $\frac12\log|G|$
for orbifolds by a finite group $G$ (Proposition~\ref{prop:index},
Corollary~\ref{cor:F-index}).
\end{mainthm}

\begin{mainthm}[Nested balls] \tagN\
The flux of nested balls with probes in the complement of the larger ball
vanishes identically, and with the opposite sign it is infinite
(Proposition~\ref{prop:degenerate}). At a conformal fixed point, no
derivative of the ball mutual information with respect to a function of
the radius isolates $F$ (Proposition~\ref{prop:derivative}). There is no
vacuum-preserving conditional expectation onto a factor that is
entangled with a commuting factor (Proposition~\ref{prop:no-expectation}).
\end{mainthm}

\begin{mainthm}[The entropic theorems as lattice inequalities] \tagN
Let $\Phi$ be a submodular, Lorentz-invariant functional on light-cone
cuts that is continuous at boosted round cuts modulo terms
$\int G(\lambda)\,d\Omega$, and let $\phi(\rho)$ be its value on round
spheres. Then $\phi(\rho)\ge\mathbb E[\phi(\rho h_\eta)]$, where
$h_\eta=(\cosh\eta-\sinh\eta\,u)^{-1}$ and $u$ is a coordinate of a
uniform point of $S^{d-2}$; equivalently, $\phi$ is concave as a function
of the area $\rho^{d-2}$ (of $\log\rho$ in $d=2$). This is the $c$-theorem
in $d=2$, the $F$-theorem in $d=3$, and in $d=4$, applied to the entropy
minus that of the ultraviolet fixed point, the bound $a(\rho)\le a_{\rm UV}$
for $a(\rho)=(\rho^2s''-\rho s')/8$; for $d\ge5$ it constrains only the
coefficient of $\rho^{d-4}$ (Lemma~\ref{lem:sorting},
Theorems~\ref{thm:averaging}, \ref{thm:concavity},
Corollary~\ref{cor:dims}).
\end{mainthm}

\begin{mainthm}[No crossings] \tagN
For any finite family of cuts there is an arbitrarily small monotone
perturbation, depending continuously on the direction, after which every
comparator of every sorting network acts on cuts that coincide near the
set where they cross over. Hence submodularity is needed only for such
pairs, for which it is the sector inequality of
Proposition~\ref{prop:sector-flux}, and no region with a null corner
occurs. The entropic theorems then follow from the sector fluxes, given
that they are second differences of a functional that is continuous at
round cuts (Theorem~\ref{thm:nocorners}, Corollary~\ref{cor:band},
Theorem~\ref{thm:flux-entropic}).
\end{mainthm}

\begin{figure}[t]
\centering
\begin{tikzpicture}[
  box/.style={draw, rounded corners=2pt, align=center, font=\small,
    minimum height=0.95cm, inner sep=3pt, text width=4.3cm},
  e/.style={box, fill=green!7},
  n/.style={box, fill=blue!6},
  c/.style={box, fill=red!6, dashed},
  w/.style={box, fill=gray!12},
  ar/.style={-{Stealth[length=2.2mm]}, thick},
  da/.style={-{Stealth[length=2.2mm]}, thick, dashed, red!60!black}]
\node[e] (core) at (0,0) {Inputs valid in every $d$\\ (companion paper)};
\node[e] (borch) at (4.9,0) {Borchers, Ceyhan--Faulkner\\ ($P\ge0$)};
\node[n] (geo) at (9.8,0) {Light-cone geometry\\ (Lemma~\ref{lem:cone})};
\node[n] (A) at (0,-1.9) {Thm.~A: null cuts\\ (Thm.~\ref{thm:cut-qnec})};
\node[n] (B) at (4.9,-1.9) {Thm.~B: sector flux\\ (Prop.~\ref{prop:sector-flux})};
\node[n] (C) at (9.8,-1.9) {Thm.~C: crossings\\ (Prop.~\ref{prop:cross})};
\node[n] (corner) at (7.35,-3.8) {Thms.~F, G: lattice form,\\ no crossings (Secs.~\ref{sec:lattice}, \ref{sec:fluxes})};
\node[c] (Fa) at (7.35,-5.6) {Entropic $F$- and $a$-theorems\\ (given Hyps.~\ref{hyp:potential}, \ref{hyp:continuity})};
\node[n] (D) at (0,-3.8) {Thm.~D: fixed-point values\\ (Cor.~\ref{cor:F-index})};
\node[w] (E) at (0,-5.6) {Thm.~E: the flux of\\ nested balls is degenerate};
\draw[ar] (core) -- (A);
\draw[ar] (borch) -- (A);
\draw[ar] (core) -- (B);
\draw[ar] (geo) -- (B);
\draw[ar] (geo) -- (C);
\draw[ar] (B) -- (corner);
\draw[ar] (C) -- (corner);
\draw[da] (corner) -- (Fa);
\draw[ar] (core.south west) -- ++(-0.3,0) |- (D.west);
\node[font=\scriptsize, align=left, anchor=north west] at (-2.0,-6.45)
 {\textcolor{green!45!black}{$\blacksquare$} established \quad
  \textcolor{blue!65!black}{$\blacksquare$} new, proved here \quad
  \textcolor{red!65!black}{$\blacksquare$} open \quad
  \textcolor{gray}{$\blacksquare$} negative result};
\end{tikzpicture}
\caption{Logical structure of the paper. Solid arrows are proved
implications. The dashed arrow is what Hypotheses~\ref{hyp:potential}
and~\ref{hyp:continuity} (a potential for the sector fluxes, continuous
at round cuts, with the Markov subtraction in $d\ge4$) would give.}
\label{fig:logic}
\end{figure}
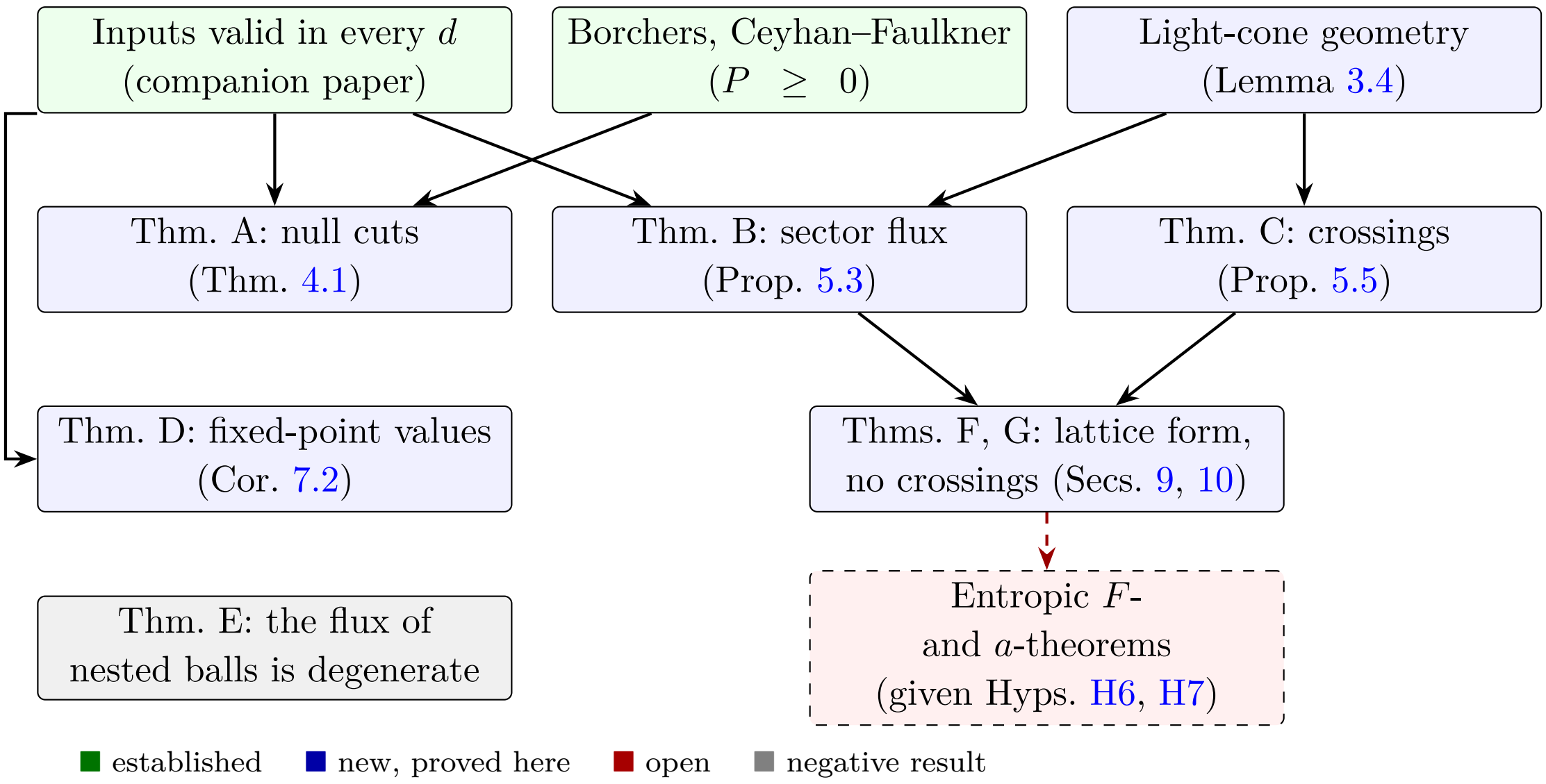

Figure~\ref{fig:logic} shows how the results depend on each other.
Theorem~A carries the energy route of the companion paper to every
dimension, but only for null cuts, whose areas do not depend on the cut.
Theorems~B and~C show why it does not reach the round spheres of the $F$-
and $a$-theorems, and locate the missing step. Theorem~D shows that the
fixed-point method of the companion paper extends to the $a$-type
coefficient but not to $F$. Theorem~E shows why fluxes of nested balls cannot
replace the sector construction. Theorems~F and~G show that the missing step of Theorem~C can be
replaced by two hypotheses that involve no corners and no touching
sectors; Section~\ref{sec:whichF} shows that the sector fluxes determine
differences of the $F$-function, so that the fixed-point value is a
normalisation, and Section~\ref{sec:tests} tests the conclusions.

\subsection{Relation to the companion paper}

We cite the companion paper~\cite{Rashkov:2026a} for the modular theory,
the CRN chain rule, increasing differences, the doubled half-sided
modular inclusion, the swap form of the split vector and the
finite-energy hypothesis, and we use its numbering. Its two-dimensional
results are recovered here as the case $d=2$ of the sector construction
(Proposition~\ref{prop:sector-flux}(e)) and of the finite-index bound
(Proposition~\ref{prop:index}). The entanglement classes and CRN cocycles
are those of~\cite{Rashkov:2026wmw}.

\subsection{Organisation}

Section~\ref{sec:setting} fixes the setting and collects the inputs from
the companion paper. Section~\ref{sec:modular} describes the modular
structure that is available in higher dimensions: null cuts, balls and
the light cone. Section~\ref{sec:cuts} proves the energy representation
for null cuts. Section~\ref{sec:sectors} treats the
strong-subadditivity step on the light cone. Section~\ref{sec:nested}
shows that the flux of nested balls is degenerate.
Section~\ref{sec:fixed} treats fixed-point values.
Section~\ref{sec:cohomology} discusses the cohomological structures.
Section~\ref{sec:lattice} gives the lattice form of the entropic theorems
and removes the crossings, Section~\ref{sec:fluxes} relates it to the
sector fluxes, Section~\ref{sec:whichF} discusses the normalisation of
$F$ and the finite split energy, and Section~\ref{sec:tests} reports
holographic and lattice tests. Section~\ref{sec:conjectures} collects the
conjectures, the open problems and the outlook.
Appendix~\ref{app:checks} records the checks.
\section{Setting, hypotheses and dimension-independent inputs}
\label{sec:setting}

We work on $d$-dimensional Minkowski space, $d\ge2$, with coordinates
$x=(u,v,y)$, $u=t-x^1$, $v=t+x^1$, $y\in\R^{d-2}$, and metric
$ds^2=-du\,dv+|dy|^2$. The wedges $L_a=\{u>a,\ v<0\}$ and
$R_b=\{u<0,\ v>b\}$ are the products of the two-dimensional wedges of the
companion paper with $\R^{d-2}$. A \emph{diamond} is the causal
completion of an open ball in a spacelike hyperplane; $D_R$ denotes the
diamond of the ball of radius $R$ centred at the origin of the time-zero
hyperplane.

\begin{hyp}[Net]
\label{hyp:net}
$O\mapsto\cA(O)$ is a net of von Neumann algebras on a separable Hilbert
space $\cH$, satisfying isotony, locality and Poincar\'e covariance under
a strongly continuous unitary representation $U$ with positive energy.
There is a unique invariant unit vector $\Omega$, and the
Bisognano--Wichmann property holds for wedges.
\end{hyp}

\begin{hyp}[Split property with finite gap mutual information]
\label{hyp:split}
If $D$ and $\tilde D$ are diamonds with $\bar D\subset\tilde D$, there is
a type I factor $\cN$ with $\cA(D)\subset\cN\subset\cA(\tilde D)$, and
$I\bigl(\cA(D):\cA(\tilde D)'\bigr)<\infty$.
\end{hyp}

Mutual information is defined as in the companion paper: for commuting
von Neumann algebras $\cX,\cY$ whose pair is split,
$I(\cX:\cY)=S\bigl(\omega|_{\cX\vee\cY}\,\|\,\omega_\cX\otimes\omega_\cY\bigr)$,
the Araki relative entropy~\cite{Araki:1976} of the vacuum state
$\omega=\ip\Omega{\cdot\,\Omega}$ with respect to the product of its
restrictions. For regions we write $I(O_1:O_2)$. A \emph{probe} for a
region $O$ is a diamond $Y$ with $\bar Y\subset O$. The split property
follows from modular nuclearity~\cite{Buchholz:1990}; finiteness of the
gap mutual information is an additional assumption, as in $d=2$.

\subsection{Inputs that do not depend on the dimension}
\label{subsec:inputs}

The following results of the companion paper use only
Hypotheses~\ref{hyp:net} and~\ref{hyp:split}, the modular theory of the
algebras involved and the CRN chain rule. None of their proofs uses the
dimension.
\begin{enumerate}[label=\textup{(\alph*)}]
\item \emph{Increasing differences}~\cite[Lemma~5.1,
Thm.~5.3]{Rashkov:2026a}. If $\cX_1\subset\cX_2$ are von Neumann algebras,
$Y_1\subset Y_2$ are diamonds, $(\cX_2,\cA(Y_2))$ is split and
$I(\cX_2:Y_2)<\infty$, then
\[
I(\cX_2:Y_1)-I(\cX_1:Y_1)\le I(\cX_2:Y_2)-I(\cX_1:Y_2).
\]
The proof approximates $\cA(Y_1)$ by type I factors and uses the
three-party identity for CRN cocycles. The companion paper states it for
wedges; the proof applies verbatim to any split pair of algebras.
\item \emph{Swap form of the split vector}~\cite[Lemma~7.2]{Rashkov:2026a}.
For a type I factor $\cN\supset\cA(Y)$ and a normal state $\theta$ on $\cN$
there is a unit vector $\Psi_{\cN,\theta}\in\cH\otimes\cH$ inducing
$x\otimes y\mapsto\omega(xy)$ on $\cN'\vNt\cN$, whose restriction to the
first copy is $\theta\otimes\omega_{\cN'}$.
\item \emph{Ceyhan--Faulkner}~\cite{CF:2018},
\cite[Thm.~7.4]{Rashkov:2026a}. Let $(\cM_c)_{c\ge0}$ be the algebras of a
half-sided modular inclusion with vacuum $\Xi$ and translation generator
$P\ge0$, and let the input vector have finite energy and finite relative
entropy $S(c)$ on $\cM_c$ for $c\ge0$. Then $S$ is convex on $(0,\infty)$
and $-\partial^+S(c)\le2\pi E_{\min}(c)\le-\partial^-S(c)$, where
$E_{\min}(c)$ is the infimum of $\ip\phi{P\phi}$ over vectors with the
same state on $\cM_c$ and finite relative entropy on $\cM_c'$. The
infimum is approached by the Connes cocycle flow.
\item \emph{Zero-flux criterion}~\cite[Prop.~5.5]{Rashkov:2026a}. Equality
$I(\cX_2:Y)=I(\cX_1:Y)$ holds if and only if the entanglement cocycle of
$(\cX_2,\cA(Y))$ lies in $\cX_1\vee\cA(Y)$, by Petz's sufficiency
theorem~\cite{Petz:1986b}.
\item \emph{Modular invariance}~\cite[Prop.~3.9]{Rashkov:2026a}. If
$\cN\subset\cM$, $\Omega$ is cyclic for $\cN$ and separating for $\cM$,
and the modular group of $(\cM,\Omega)$ leaves $\cN$ invariant, then
$\cN=\cM$. In particular a proper half-sided modular inclusion admits no
vacuum-preserving conditional expectation.
\end{enumerate}

The finite-energy hypothesis takes the same form as in $d=2$. We keep
the numbering of the companion paper, whose Hypothesis~H3, an
ultraviolet bound on the wedge flux, is not needed here.

\setcounter{hyp}{3}
\begin{hyp}[Finite-energy purification]
\label{hyp:energy}
For every probe $Y$ of $R_0$ there is a unit vector
$\Phi\in\cH\otimes\cH$ with $\ip\Phi{(P_u\otimes\mathbf1)\Phi}<\infty$ that
induces $x\otimes y\mapsto\omega(xy)$ on $\cA(L_0)\vNt\cA(Y)$.
\end{hyp}

By input~(b), Hypothesis~\ref{hyp:energy} holds if for every such $Y$
some product state $\theta\otimes\omega_{\cN'}$, with
$\cA(Y)\subset\cN\subset\cA(\hat D)$ and $\bar{\hat D}\subset R_0$, has
finite averaged null energy~\cite[Prop.~7.3]{Rashkov:2026a}.
\section{Modular structure in higher dimensions}
\label{sec:modular}

In $d=2$ every region used in the entropic proof is a wedge or a diamond
whose edge is moved by null translations, and the modular groups involved
act geometrically by Bisognano--Wichmann. In higher dimensions three
families of regions are relevant, and they behave differently: cuts of a
null plane, balls, and cuts of a light cone.

\subsection{Null cuts}
\label{subsec:cuts}

A \emph{cut} is a bounded continuous function
$\gamma:\R^{d-2}\to[0,\infty)$. Let $\Sigma_\gamma=\{(u,0,y):u\le\gamma(y)\}$
be the part of the null plane $v=0$ behind the cut, and define the
\emph{null-cut region}
\[
L_\gamma:=\operatorname{int}\bigl(\bar R_0\cup\Sigma_\gamma\bigr)' ,
\]
where $'$ denotes the causal complement. For $\gamma\equiv a$ this is the
wedge $L_a$.

\begin{lem}[Null-cut regions] \tagN
\label{lem:cut}
\begin{enumerate}[label=\textup{(\alph*)}]
\item $L_\gamma=\{(u,v,y):\ v<0,\ u>\hat\gamma_v(y)\}$, where
$\hat\gamma_v(y)=\sup_{y'}\bigl[\gamma(y')-|y-y'|^2/|v|\bigr]$.
\item $L_\gamma$ is causally complete up to boundary, and
$\gamma\le\gamma'$ implies $L_{\gamma'}\subset L_\gamma$.
\item $L_{\gamma+c}=L_\gamma+c\,e_u$ for $c\ge0$, and the boost
$\Lambda_\mu:(u,v,y)\mapsto(\mu u,v/\mu,y)$ maps $L_\gamma$ onto
$L_{\mu\gamma}$.
\item $L_{\sup\gamma}\subset L_\gamma\subset L_0$, so $\Omega$ is cyclic and
separating for $\cA(L_\gamma)$.
\end{enumerate}
\end{lem}

\begin{proof}
(a) Points $p=(u,v,y)$ and $(u',v',y')$ are spacelike separated if and
only if $-(u-u')(v-v')+|y-y'|^2>0$. Spacelike separation from $\bar R_0$
is equivalent to $u>0$, $v<0$. For such $p$ and a point $(u',0,y')$ with
$u'\le\gamma(y')$ the condition reads $(u-u')|v|+|y-y'|^2>0$, which holds
for all such points if and only if $u>\gamma(y')-|y-y'|^2/|v|$ for every
$y'$, that is $u>\hat\gamma_v(y)$; the supremum is attained because
$\gamma$ is bounded and continuous. If $u<\hat\gamma_v(y)$, a maximiser
$y'$ gives a timelike separated point $(\gamma(y'),0,y')$. Since
$\hat\gamma_v\ge\gamma\ge0$, the condition $u>0$ is implied. (b) A causal
complement is causally complete, and enlarging $\gamma$ enlarges
$\Sigma_\gamma$. (c) $\widehat{(\gamma+c)}_v=\hat\gamma_v+c$ and
$\widehat{(\mu\gamma)}_{v/\mu}=\mu\hat\gamma_v$. (d) The inclusions follow
from (b). $L_\gamma$ is open and nonempty and its causal complement
contains $R_0$, so the Reeh--Schlieder theorem applies.
\end{proof}

\begin{prop}[Uniform translates of a cut] \tagE, by Borchers' theorem
\label{prop:cut-hsmi}
Assume Hypothesis~\ref{hyp:net}. Let $\gamma$ be a cut and $\Delta_\gamma$
the vacuum modular operator of $\cM_\gamma=\cA(L_\gamma)$. For $c>0$,
$(\cA(L_{\gamma+c})\subset\cM_\gamma,\Omega)$ is a $(-)$half-sided modular
inclusion with translations $U(c)=e^{icP_u}$, and
\[
\Delta_\gamma^{-is}\,\cA(L_{\gamma+c})\,\Delta_\gamma^{is}=\cA(L_{\gamma+e^{2\pi s}c})
\qquad(s\in\R,\ c\ge0).
\]
\end{prop}

\begin{proof}
By Lemma~\ref{lem:cut}(b),(c), $U(c)\cM_\gamma U(c)^*=\cA(L_{\gamma+c})\subset\cM_\gamma$
for $c\ge0$. The generator $P_u$ is positive by the spectrum condition,
$\Omega$ is invariant, and $\Omega$ is cyclic and separating for
$\cM_\gamma$ by Lemma~\ref{lem:cut}(d). Borchers'
theorem~\cite{Borchers:1992} gives
$\Delta_\gamma^{-is}U(c)\Delta_\gamma^{is}=U(e^{2\pi s}c)$, and Wiesbrock's
theorem~\cite{Wiesbrock:1993} gives the half-sided property. Since
$\Delta_\gamma^{is}$ preserves $\cM_\gamma$, conjugating
$\cA(L_{\gamma+c})=U(c)\cM_\gamma U(c)^*$ gives the last formula.
\end{proof}

The modular group of a wiggly cut is not expected to act geometrically on
local observables; it does so only in special cases~\cite{CTT:null,MTW:2022}.
Proposition~\ref{prop:cut-hsmi} says that it nevertheless acts
geometrically on the translates of its own cut, by dilating the uniform
translation parameter. This generalises the modular covariance of the
wedge family~\cite[Prop.~4.7]{Rashkov:2026a}. For non-uniform deformations
the half-sided property is an assumption, made by Ceyhan and Faulkner
for their quantum null energy condition for general
cuts~\cite{CF:2018,MTW:2022}; see Hypothesis~\ref{hyp:NP}.

\subsection{Balls}
\label{subsec:balls}

The entropic $F$- and $a$-theorems concern balls. For a conformal field
theory the vacuum modular group of the diamond $D_R$ acts geometrically,
by the conformal flow generated by
\begin{equation}
\xi_R=\frac{\pi}{R}\bigl(R^2-t^2-r^2\bigr)\partial_t-\frac{2\pi t}{R}\,r\,\partial_r ,
\label{eq:ckv}
\end{equation}
with modular Hamiltonian $K_R=\frac\pi R\,(R^2P_0-K_0)$, where $P_0$ is the
energy and $K_0$ the time component of the special conformal
generators~\cite{HislopLongo:1982,BGL:1993,Casini:2011cmp}. This flow maps
$D_R$ onto itself. Away from fixed points the modular group of a ball is
not geometric: already for the free massive scalar field it corresponds
to no geometric action~\cite{LongoMorsella:2026}.

\begin{prop}[Concentric balls] \tagN
\label{prop:balls}
Let $\cA$ be a conformal net, $0<R_1<R_2$, and let $D_{R_1}\subset D_{R_2}$
be concentric diamonds.
\begin{enumerate}[label=\textup{(\alph*)}]
\item The inclusion $\cA(D_{R_1})\subset\cA(D_{R_2})$ is not a half-sided
modular inclusion, of either sign.
\item On the time axis, the flow of~\eqref{eq:ckv} is
$t(s)=R\tanh\bigl(\pi s+\operatorname{artanh}(t(0)/R)\bigr)$. It moves the
upper tip of $D_{R_1}$ above $t=R_1$ for $s>0$ and the lower tip below
$t=-R_1$ for $s<0$; no flow of the family~\eqref{eq:ckv} maps $D_{R_1}$
onto $D_{R_2}$.
\end{enumerate}
By contrast, diamonds that share a tip are images of null-translated
wedges under conformal maps, and their inclusions are half-sided
modular~\cite{BGL:1993}.
\end{prop}

\begin{proof}
(a) Suppose the inclusion were $(\mp)$half-sided. By Wiesbrock's
theorem~\cite{Wiesbrock:1993}, $\log\Delta_{R_1}-\log\Delta_{R_2}=\pm2\pi P$
for the generator $P\ge0$ of a one-parameter group with
$\Delta_{R_2}^{it}P\Delta_{R_2}^{-it}=e^{\mp2\pi t}P$. In a conformal net
$\log\Delta_R=-K_R$ is the image of an element of the conformal Lie
algebra under the derived representation, which is injective because the
algebra is simple and the representation is nontrivial. Hence
$X=K_{R_2}-K_{R_1}$ would be an eigenvector of $\operatorname{ad}K_{R_2}$
with nonzero eigenvalue, and therefore nilpotent in the
$\mathfrak{sl}(2,\R)$ spanned by $P_0$, $K_0$ and the dilation. But
\[
X=\pi\Bigl[(R_2-R_1)P_0+\Bigl(\frac1{R_1}-\frac1{R_2}\Bigr)K_0\Bigr]
\]
has positive coefficients of $P_0$ and $K_0$. Such elements generate
conjugates of the compact conformal time evolution $P_0+K_0$; they are
elliptic, not nilpotent. Concretely, on the time axis $P_0$, the dilation
and $K_0$ act as $\partial_t$, $t\partial_t$ and $t^2\partial_t$, and $X$
acts as $\pi[(R_2-R_1)+(R_1^{-1}-R_2^{-1})t^2]\partial_t$, a vector field
without zeros, whereas a nilpotent element has exactly one zero on the
compactified axis. This is a contradiction.
(b) On $r=0$, \eqref{eq:ckv} gives $\dot t=\frac\pi R(R^2-t^2)$, whose
solution is the stated one. A flow of $\xi_{R'}$ maps the tips $\pm R_1$
of $D_{R_1}$ to $R'\tanh(\pi s\pm\alpha)$, $\alpha=\operatorname{artanh}(R_1/R')$
(for $R_1<R'$; the case $R_1\ge R'$ is similar), and the image is a
diamond centred on the axis. It equals
$D_{R_2}$ only if the tips are $\pm R_2$, which forces
$\tanh(\pi s+\alpha)=\tanh(\alpha-\pi s)$, hence $s=0$ and $R_1=R_2$.
\end{proof}

\subsection{The light cone}
\label{subsec:cone}

The Casini--Huerta construction places the edges of the balls on the
future light cone $N^+=\{r(1,\Omega):r\ge0,\ \Omega\in S^{d-2}\}$ of a
point, here the origin~\cite{Casini:2012pa,CHMY:2015,Casini:2016ifg}. A
\emph{cone cut} is a continuous function $\lambda:S^{d-2}\to(0,\infty)$;
it determines the edge $\{\lambda(\Omega)(1,\Omega)\}$ and the diamond
$D_\lambda$ bounded by it. Round spheres at time $R$ are the cuts
$\lambda\equiv R$.

\begin{lem}[Cone cuts] \tagN, elementary
\label{lem:cone}
\begin{enumerate}[label=\textup{(\alph*)}]
\item The induced metric on the edge of a cone cut $\lambda$ is
$\lambda(\Omega)^2d\Omega^2$, so its area element is
$\lambda^{d-2}d\Omega$. The induced metric on a cut $u=\gamma(y)$ of the
null plane $v=0$ is $|dy|^2$, independent of $\gamma$.
\item A Lorentz transformation $\Lambda$ fixing the origin maps $N^+$ onto
itself and a cut $\lambda$ to the cut $\lambda^\Lambda$ with
$\lambda^\Lambda(\varphi_\Lambda\Omega)=k_\Lambda(\Omega)\lambda(\Omega)$,
where $\varphi_\Lambda$ is the induced conformal map of $S^{d-2}$ and
$k_\Lambda(\Omega)$ is the time component of $\Lambda(1,\Omega)$. The boosts
of the round cut $\lambda\equiv R$ are the cuts
$\lambda(\Omega)=R/(\cosh\eta-\sinh\eta\,n\cdot\Omega)$; equivalently,
$1/\lambda$ is a positive affine function of $\Omega$.
\item Let $d\ge3$, let $U\subset S^{d-2}$ contain two distinct points and
let $I\subset(0,\infty)$ be an interval. If $r(1,\Omega)+w\in N^+$ for all
$\Omega\in U$ and $r\in I$, then $w=0$. For $d=2$ and $U=\{\Omega\}$, every
$w\in\R(1,\Omega)$ has this property.
\end{enumerate}
\end{lem}

\begin{proof}
(a) On $N^+$, $dt=dr$, so $-dt^2+dr^2+r^2d\Omega^2$ restricts to
$r^2d\Omega^2$, and on the edge $r=\lambda(\Omega)$ the terms in $d\lambda$
cancel. On the null plane, $ds^2=-du\,dv+|dy|^2$ restricts to $|dy|^2$ on
$\{v=0\}$. (b) $\Lambda(1,\Omega)$ is a future null vector, equal to
$k_\Lambda(\Omega)(1,\varphi_\Lambda\Omega)$. For a boost of rapidity
$\eta$ along $n$, $k_{\Lambda^{-1}}(\Omega')=\cosh\eta-\sinh\eta\,n\cdot\Omega'$
and $k_\Lambda(\Omega)k_{\Lambda^{-1}}(\varphi_\Lambda\Omega)=1$.
(c) $r(1,\Omega)+w\in N^+$ gives
$2r(\Omega\cdot\vec w-w^0)+|\vec w|^2-(w^0)^2=0$ for all $r\in I$. Hence
$\Omega\cdot\vec w=w^0$ for every $\Omega\in U$, and $|\vec w|=|w^0|$. If
$w\ne0$ this forces $\Omega=\operatorname{sign}(w^0)\vec w/|\vec w|$ for
every $\Omega\in U$, which is impossible for two distinct points.
\end{proof}

Part (a) is the dimensional origin of the difficulty. On the null plane
the area of a cut does not depend on the cut, so differences of entropies
of null-cut regions are free of area-law divergences, which is why the
constructions of Section~\ref{sec:cuts} are finite in every $d$. On the
light cone the area of a cut is $\int\lambda^{d-2}d\Omega$; it is
independent of $\lambda$ only for $d=2$, where $S^0$ consists of two
points.

\begin{rem}[Conformal fixed points]
\label{rem:cft-cone}
In a conformal theory the special conformal transformations
$x\mapsto(x-b\,x^2)/(1-2b\cdot x+b^2x^2)$ fix the origin and act on $N^+$,
where $x^2=0$, by $x\mapsto x/(1-2b\cdot x)$. In terms of
$\sigma=1/\lambda$ this is $\sigma(\Omega)\mapsto\sigma(\Omega)-2b\cdot(1,\Omega)$,
a translation by an affine function of $\Omega$ that keeps each generator.
By Lemma~\ref{lem:cone}(b) the boosted round cuts are exactly the cuts
with affine $\sigma$. So at a fixed point the round spheres of the $F$-
and $a$-theorems lie in orbits of one-parameter groups that move the cut
along the generators, and half-sided modular structure on the light cone
is available; this is the setting in which Casini, Test\'e and Torroba
establish the Markov property~\cite{CTT:null,Casini:2016ifg,CTT:all}.
Away from fixed points it is not (Corollary~\ref{cor:noenergy}).
\end{rem}
\section{Null energy for null cuts}
\label{sec:cuts}

The energy route of the companion paper~\cite[Sec.~7]{Rashkov:2026a}
needs a half-sided modular family and a probe region spacelike to all its
members. Proposition~\ref{prop:cut-hsmi} supplies the first for every cut
of the null plane, in every dimension.

\subsection{Convexity under null translation}

Fix a probe $Y$ with $\bar Y\subset R_0$, a diamond $\hat D$ with
$\bar Y\subset\hat D$, $\bar{\hat D}\subset R_0$, and a type I factor
$\cA(Y)\subset\cN\subset\cA(\hat D)$. Since
$\cA(L_\gamma)\subset\cA(L_0)\subset\cA(\hat D)'\subset\cN'$, the pair
$(\cA(L_\gamma),\cA(Y))$ is split and $I(L_\gamma:Y)<\infty$ for every
cut, exactly as in~\cite[Lemma~2.1]{Rashkov:2026a}. Put
$\cM_c(\gamma,Y)=\cA(L_{\gamma+c})\vNt\cA(Y)$ on $\cH\otimes\cH$,
$\Xi=\Omega\otimes\Omega$, and let
\[
E^\gamma_{\min}(c,Y)=\inf\Bigl\{\ip\Phi{(P_u\otimes\mathbf1)\Phi}:\
\omega_\Phi|_{\cM_c(\gamma,Y)}=\nu_Y,\ S\bigl(\Phi\|\Xi;\cM_c(\gamma,Y)'\bigr)<\infty\Bigr\},
\]
with $\nu_Y(x\otimes y)=\omega(xy)$.

\begin{thm}[Null translation of an arbitrary cut] \tagN\ (conditional on Hypothesis~\ref{hyp:energy})
\label{thm:cut-qnec}
Assume Hypotheses~\ref{hyp:net}, \ref{hyp:split} and~\ref{hyp:energy}. For
every cut $\gamma$ and every probe $Y$ with $\bar Y\subset R_0$, the
function $c\mapsto I(L_{\gamma+c}:Y)$ is non-increasing and convex on
$(0,\infty)$, and
\[
-\partial_c^+I(L_{\gamma+c}:Y)\ \le\ 2\pi E^\gamma_{\min}(c,Y)\ \le\
-\partial_c^-I(L_{\gamma+c}:Y).
\]
In particular $-\partial_cI(L_{\gamma+c}:Y)=2\pi E^\gamma_{\min}(c,Y)$ for
almost every $c$, and the infimum is approached by the Connes cocycle flow
of the commutant.
\end{thm}

\begin{proof}
The family $\cM_c(\gamma,Y)$ is the tensor product of the half-sided
family of Proposition~\ref{prop:cut-hsmi} with the fixed algebra $\cA(Y)$,
so it is half-sided modular for $(\Xi,U(\cdot)\otimes\mathbf1)$; the proof
is that of~\cite[Lemma~7.1]{Rashkov:2026a}. The relative entropy of $\nu_Y$ with
respect to $\Xi$ on $\cM_c(\gamma,Y)$ is $I(L_{\gamma+c}:Y)$, which is
finite. The vector $\Phi$ of Hypothesis~\ref{hyp:energy} induces $\nu_Y$
on $\cA(L_0)\vNt\cA(Y)\supset\cM_0(\gamma,Y)$, so one hypothesis serves for
all cuts. Input~(c) of Section~\ref{subsec:inputs} applies with $b_0=0$.
\end{proof}

Theorem~\ref{thm:cut-qnec} is a quantum null energy condition for vacuum
mutual information, valid for arbitrary cuts in every dimension and
conditional only on Hypothesis~\ref{hyp:energy}. For $\gamma\equiv a$ it
reduces to~\cite[Cor.~7.8(a,b)]{Rashkov:2026a}. It does not by itself give a
$c$-function: in $d\ge3$ the supremum over probes of the flux
$I(L_\gamma:Y)-I(L_{\gamma+c}:Y)$ grows with the transverse size of the
probes (Remark~\ref{rem:strip}).

\subsection{Non-uniform deformations}

For a deformation $\gamma\to\gamma+sf$ with a non-constant profile
$f\ge0$ one needs more than Poincar\'e covariance. The following
hypothesis is the operator-algebraic content of the null-plane modular
Hamiltonian $K_\gamma=2\pi\int dy\int du\,(u-\gamma(y))T_{uu}$ of Casini,
Test\'e and Torroba~\cite{CTT:null}. Ceyhan and Faulkner assume it for
their QNEC for general cuts~\cite{CF:2018}, and Morinelli, Tanimoto and
Wegener verify its modular part for the free scalar field~\cite{MTW:2022}.

\begin{hyp}[Null-plane deformations]
\label{hyp:NP}
For every bounded continuous $f\ge0$ there is a strongly continuous
unitary group $V_f(s)=e^{is\cE(f)}$ with $\cE(f)\ge0$, $\cE(f)\Omega=0$,
$\cE(f)\le\|f\|_\infty P_u$ in the sense of forms, and
$V_f(s)\cA(L_\gamma)V_f(s)^*=\cA(L_{\gamma+sf})$ for every cut $\gamma$ and
$s\ge0$.
\end{hyp}

\begin{prop}[Local version] \tagN\ (conditional on Hypotheses~\ref{hyp:energy} and~\ref{hyp:NP})
\label{prop:local}
Under Hypotheses~\ref{hyp:net}, \ref{hyp:split}, \ref{hyp:energy}
and~\ref{hyp:NP}, for every cut $\gamma$, profile $f\ge0$ and probe $Y$
with $\bar Y\subset R_0$: the inclusion
$\cA(L_{\gamma+f})\subset\cA(L_\gamma)$ is half-sided modular with
translations $V_f$, and $s\mapsto I(L_{\gamma+sf}:Y)$ is convex, with
$-\partial_s^\pm I$ bracketing $2\pi$ times the minimal value of
$\ip\Phi{(\cE(f)\otimes\mathbf1)\Phi}$ over admissible $\Phi$.
\end{prop}

\begin{proof}
As for Proposition~\ref{prop:cut-hsmi} and Theorem~\ref{thm:cut-qnec},
with $V_f$ in place of $U$. The vector of Hypothesis~\ref{hyp:energy} has
finite $\cE(f)$-energy because $\cE(f)\le\|f\|_\infty P_u$.
\end{proof}

In words: under NP, the second variation of vacuum mutual information
along any null deformation of a cut is non-negative. For conformal field
theories on the light cone, a related superadditivity of mutual
information has been derived from the Markov property~\cite{CTT:MI}.
\section{The strong-subadditivity step on the light cone}
\label{sec:sectors}

The Casini--Huerta argument applies strong subadditivity to diamonds
whose edges lie on the light cone $N^+$ of
Section~\ref{subsec:cone}~\cite{Casini:2012pa,CHMY:2015}. This section
gives the part of it that can be made rigorous with the tools of the
companion paper, and identifies the part that cannot.

\subsection{Sector regions}

Let $\Omega_1\subset S^{d-2}$ be open and $x:\bar\Omega_1\to(0,\infty)$
continuous. Put
\[
C_x=\{r(1,\Omega):\Omega\notin\Omega_1,\ r\ge0\}\cup\{r(1,\Omega):\Omega\in\Omega_1,\ 0\le r\le x(\Omega)\},
\qquad
L_x:=\operatorname{int}C_x' .
\]
$L_x$ is the part of the exterior of the diamond that lies beyond the
cut over the sector $\Omega_1$. For a second open sector $\Omega_2$ and
$y:\bar\Omega_2\to(0,\infty)$ define $R_y$ in the same way. For
$p=(t,r\Theta)$ with $|t|<r$, let
$\mathrm{cap}^+(p)=\{\Omega:\Theta\cdot\Omega>t/r\}$; it is the set of
directions whose generator of $N^+$ enters the causal future $J^+(p)$
(Appendix~\ref{app:checks}).

\begin{lem}[Sector regions] \tagN
\label{lem:sector}
\begin{enumerate}[label=\textup{(\alph*)}]
\item If $x\le x'$ on $\bar\Omega_1$, then $L_{x'}\subset L_x$.
\item Every $p\in L_x$ satisfies $|t_p|<r_p$ and $\mathrm{cap}^+(p)\subset\Omega_1$.
\item If $\Omega_1\cap\Omega_2=\emptyset$, then $L_x$ and $R_y$ are
spacelike separated. Consequently, for every probe $Y$ with
$\bar Y\subset R_y$, the pair $(\cA(L_x),\cA(Y))$ is split and
$I(L_x:Y)<\infty$ under Hypothesis~\ref{hyp:split}.
\item For a Lorentz transformation $\Lambda$ fixing the origin,
$\Lambda L_x=L_{x^\Lambda}$, with sector $\varphi_\Lambda\Omega_1$ and
$x^\Lambda$ as in Lemma~\ref{lem:cone}(b).
\item For $d=2$, $\Omega_1=\{+\}$ and $\Omega_2=\{-\}$, the regions
$L_x$ and $R_y$ are the wedges $R_{2x}$ and $L_{2y}$ of~\cite{Rashkov:2026a}.
\item For $d\ge3$, no translation maps $L_x$ onto $L_{x'}$ unless it is
the identity and $x=x'$.
\end{enumerate}
\end{lem}

\begin{proof}
(a) $C_x\subset C_{x'}$. (b) $p$ is spacelike to the origin, which lies in
$C_x$, so $|t_p|<r_p$. A direct computation shows that the generator in
direction $\Omega$ meets $J^+(p)$ exactly when $\Theta\cdot\Omega>t/r$.
Every generator over $S^{d-2}\setminus\Omega_1$ lies in $C_x$, hence
misses $J^+(p)$, so $\mathrm{cap}^+(p)\subset\Omega_1$.
(c) Let $p\in L_x$, $q\in R_y$, and suppose $q\in J^+(p)$. Then
$J^+(q)\subset J^+(p)$, so
$\mathrm{cap}^+(q)\subset\mathrm{cap}^+(p)\subset\Omega_1$. By (b) for $R_y$,
$\mathrm{cap}^+(q)\subset\Omega_2$, and $\mathrm{cap}^+(q)$ contains
$\Theta_q$ because $t_q/r_q<1$. This contradicts
$\Omega_1\cap\Omega_2=\emptyset$. The case $p\in J^+(q)$ is symmetric. For
the second statement choose a diamond $\hat D$ with
$\bar Y\subset\hat D\subset\bar{\hat D}\subset R_y$; then
$\cA(L_x)\subset\cA(R_y)'\subset\cA(\hat D)'$, and the proof
of~\cite[Lemma~2.1]{Rashkov:2026a} applies.
(d) $\Lambda$ preserves $N^+$, the origin and causal complements.
(e) The generator in direction $+$ is $\{u=0,\ v\ge0\}$ and the cut sits
at $v=2x$; then $C_x'=\{u<0,\ v>2x\}$. The other case is the same.
(f) Far along the generators over $\Omega_1$, the boundary of $L_x$
consists of points of $N^+$, since such points are not in the closure of
$J^-(C_x)$. A translation by $w$ mapping $L_x$ onto $L_{x'}$ maps these
generator segments into $N^+$, and Lemma~\ref{lem:cone}(c) gives $w=0$.
Then $C_x'=C_{x'}'$ forces $x=x'$.
\end{proof}

\begin{cor}[The energy route does not reach spheres off criticality] \tagN
\label{cor:noenergy}
Let $d\ge3$. No one-parameter group of Poincar\'e transformations maps a
round cut monotonically into nested cuts of the same light cone:
translations move the vertex, or, for sector families, are excluded by
Lemma~\ref{lem:sector}(f); boosts map a round cut to a boosted one, which
crosses it (Proposition~\ref{prop:cross} below). Borchers' theorem, and
with it Theorem~\ref{thm:cut-qnec}, therefore has no Poincar\'e
one-parameter group to work with for the deformations used in the $F$-
and $a$-theorems.
\end{cor}

\subsection{The strong-subadditivity step in sector form}

For $x\le x'$ on $\bar\Omega_1$ and a probe $Y$ with $\bar Y\subset R_y$
put $\Delta_{x,x'}(Y)=I(L_x:Y)-I(L_{x'}:Y)\ge0$, and define the
\emph{sector flux}
\[
\cD(x,x';y)=\sup_{Y:\ \bar Y\subset R_y}\Delta_{x,x'}(Y)\in[0,\infty].
\]

\begin{prop}[Sector flux] \tagN
\label{prop:sector-flux}
Assume Hypotheses~\ref{hyp:net} and~\ref{hyp:split}, and
$\Omega_1\cap\Omega_2=\emptyset$.
\begin{enumerate}[label=\textup{(\alph*)}]
\item For probes $Y_1\subset Y_2$ in $R_y$,
$\Delta_{x,x'}(Y_1)\le\Delta_{x,x'}(Y_2)$.
\item If $y\le y'$, then $\cD(x,x';y')\le\cD(x,x';y)$.
\item If $R_y$ has an increasing sequence of probes $Y_n$ such that every
probe of $R_y$ lies in some $Y_n$, then
$\cD(x,x';y)=\lim_n\Delta_{x,x'}(Y_n)$, and
$\cD(x,x';y)+\cD(x',x'';y)=\cD(x,x'';y)$ for $x\le x'\le x''$.
\item $\cD$ is Lorentz covariant: the flux for the data
$(\Omega_1,\Omega_2;x,x';y)$ equals the flux for
$(\varphi_\Lambda\Omega_1,\varphi_\Lambda\Omega_2;\,x^\Lambda,x'^\Lambda;\,y^\Lambda)$.
\item For $d=2$, $\cD$ is Kudler-Flam's flux functional, and
(a)--(d) are the inputs of his proof.
\end{enumerate}
\end{prop}

\begin{proof}
(a) Lemma~\ref{lem:sector}(a),(c) and input~(a) of
Section~\ref{subsec:inputs}. (b) The probes of $R_{y'}$ are probes of $R_y$.
(c) As in~\cite[Cor.~5.4]{Rashkov:2026a}: by (a) the supremum is the limit along
any such sequence, and the identity holds for each $Y_n$.
(d) Lorentz transformations fixing the origin are unitarily implemented
and fix $\Omega$, and Lemma~\ref{lem:sector}(d). (e)
Lemma~\ref{lem:sector}(e).
\end{proof}

\paragraph{Formal meaning.} Write $S(x,\infty,y)$ for the entropy of the
diamond whose cut is $x$ on $\Omega_1$, $y$ on $\Omega_2$ and $+\infty$ on
the rest. Formally
$\cD(x,x';y)=[S(x,\infty,\infty)-S(x',\infty,\infty)]-[S(x,\infty,y)-S(x',\infty,y)]$.
Where the cut is infinite, the edge runs along null generators and carries
no area by Lemma~\ref{lem:cone}(a), so the area terms
$\propto\int_{\Omega_1}x^{d-2}$ cancel and $\cD$ is finite in every $d$.
Part (b) is then strong subadditivity
$S(x',\infty,y)+S(x,\infty,y')\ge S(x',\infty,y')+S(x,\infty,y)$ for
deformations in two separated sectors. As in~\cite{Rashkov:2026a}, monotonicity in
$y$ is kinematic; the substantive input is (a), which gives additivity.

\begin{rem}[The kinematic exchange for sector fluxes] \tagN
\label{rem:kinematic-sector}
The step of the kinematic derivation of the companion
paper~\cite[Thm.~6.9]{Rashkov:2026a} that exchanges the supremum over
probes with the derivative holds for sector fluxes in every dimension.
Let $f\ge0$ be continuous on $\bar\Omega_1$, put $x_s=x+sf$, and suppose
a sector ultraviolet bound, the analogue of Hypothesis~H3 of the
companion paper: $\cD(x_s,x_{s'};y)\le K(s'-s)$ for $s\le s'$ in a compact
interval. Then each $I_Y(s)=I(L_{x_s}:Y)$ is $K$-Lipschitz there. Let
$d_s(Y)$ be the lower right Dini derivative of $-I_Y$ at $s$ and
$g(s)=\sup_Yd_s(Y)\le K$. Since
$I_Y(s)-I_Y(s+h)=\int_s^{s+h}d_t(Y)\,dt\le h\sup_{[s,s+h]}g$, and
$\cD(x_s,x_{s+h};y)\ge I_Y(s)-I_Y(s+h)$ for every probe,
\[
g(s)\ \le\ \liminf_{h\downarrow0}\frac{\cD(x_s,x_{s+h};y)}h\ \le\
\limsup_{h\downarrow0}\frac{\cD(x_s,x_{s+h};y)}h\ \le\ \limsup_{t\downarrow s}g(t).
\]
So the right derivative of the sector flux exists and equals $g(s)$ at
every $s$ where $g$ is upper semicontinuous from the right, without
increasing differences. In $d=2$ the companion paper obtains this
regularity, and with it the monotonicity of the $c$-function, from boost
covariance and the nesting of the probe regions: a boost turns the
deformation parameter into the position of the probe region, so $g$ is
non-increasing. In $d\ge3$ there is no such symmetry away from fixed
points. No one-parameter group of Poincar\'e transformations moves a
sector cut monotonically along the generators (Lemma~\ref{lem:sector}(f)
and Corollary~\ref{cor:noenergy}). At a conformal fixed point special
conformal transformations do (Remark~\ref{rem:cft-cone}), but there the
sector fluxes formally vanish (Section~\ref{subsec:where}). The kinematic
route therefore gives the derivative of the sector flux but not its
monotonicity, and in $d\ge3$ the content of the entropic theorems lies in
the lattice structure of Section~\ref{sec:lattice}, through
Hypotheses~\ref{hyp:potential} and~\ref{hyp:continuity}.
\end{rem}

\subsection{Crossings: what is missing for the \texorpdfstring{$F$}{F}- and \texorpdfstring{$a$}{a}-theorems}

The Casini--Huerta construction applies strong subadditivity to two
boosted round cuts $\lambda_1,\lambda_2$ of the same size: $A=D_{\lambda_1}$,
$B=D_{\lambda_2}$, with union and intersection given by
$\max(\lambda_1,\lambda_2)$ and $\min(\lambda_1,\lambda_2)$~\cite{Casini:2012pa,CHMY:2015,Casini:2016ifg}.
With $\Omega_1=\{\lambda_1>\lambda_2\}$ and $\Omega_2=\{\lambda_1<\lambda_2\}$,
this is the sector inequality with $x$, $x'$ the two cuts on $\Omega_1$
and $y$, $y'$ the two cuts on $\Omega_2$.

\begin{prop}[Boosted spheres cross] \tagN, elementary
\label{prop:cross}
Let $\lambda_1,\lambda_2$ be boosted round cuts, neither of which
dominates the other. If $d\ge3$, the sets $\Omega_1$ and $\Omega_2$ are
nonempty and open, and their closures meet along the $(d-3)$-sphere
$\Gamma=\{\lambda_1=\lambda_2\}$. If $d=2$, $\Omega_1$ and $\Omega_2$ are
the two points of $S^0$.
\end{prop}

\begin{proof}
By Lemma~\ref{lem:cone}(b), $1/\lambda_1-1/\lambda_2=\alpha+w\cdot\Omega$
is affine in $\Omega$. Since it takes both signs, $|\alpha|<|w|$, and its
zero set is the intersection of $S^{d-2}$ with a hyperplane, a
$(d-3)$-sphere across which the function changes sign. For $d=2$ the two
points of $S^0$ carry the two signs.
\end{proof}

So in $d=2$ the Casini--Huerta inequality is the sector inequality of
Proposition~\ref{prop:sector-flux}, which is Kudler-Flam's observation in
our language. In $d\ge3$ it is its limit as the gap between the sectors
closes: the edges of $A\cup B$ and $A\cap B$ have kinks along $\Gamma$, the
``null corners'' of Casini, Huerta, Myers and Yale. Their assumptions (a)
and (b), a Lorentz-invariant regularisation for regions with null corners
that satisfies strong subadditivity~\cite[Sec.~4]{CHMY:2015}, are precisely
what Proposition~\ref{prop:sector-flux} does not provide.

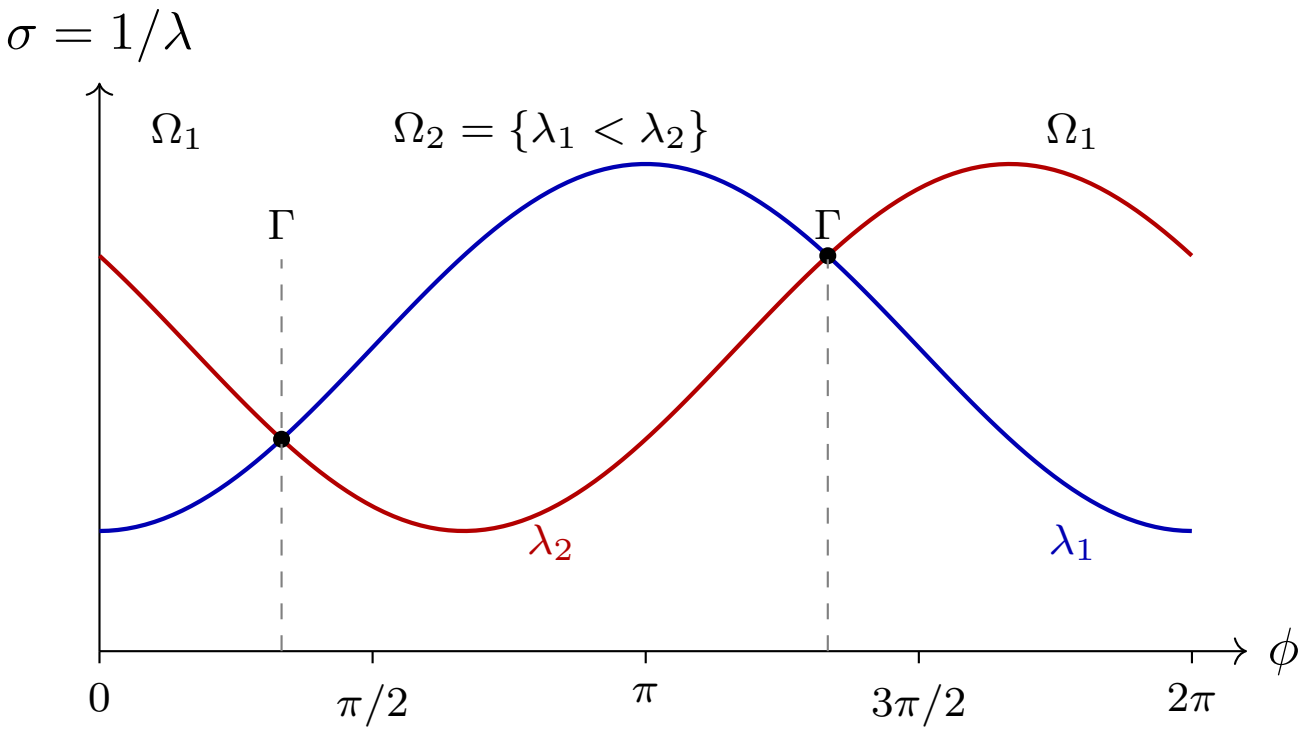
\begin{figure}[ht]
\centering
\begin{tikzpicture}[x=1.15cm,y=1.6cm]
\draw[->] (0,0) -- (6.6,0) node[right] {\small$\phi$};
\draw[->] (0,0) -- (0,2.35) node[above] {\small$\sigma=1/\lambda$};
\foreach \t/\l in {0/0,1.5708/{\pi/2},3.1416/\pi,4.7124/{3\pi/2},6.2832/2\pi}
  \draw (\t,0) -- (\t,-0.05) node[below] {\scriptsize$\l$};
\draw[thick,blue!70!black,domain=0:6.2832,samples=120]
  plot (\x,{cosh(0.7)-sinh(0.7)*cos(\x r)});
\draw[thick,red!70!black,domain=0:6.2832,samples=120]
  plot (\x,{cosh(0.7)-sinh(0.7)*cos((\x-2.0944) r)});
\fill[black] (1.0472,{cosh(0.7)-sinh(0.7)*cos(1.0472 r)}) circle (1.6pt);
\fill[black] (4.1888,{cosh(0.7)-sinh(0.7)*cos(4.1888 r)}) circle (1.6pt);
\node[font=\scriptsize,anchor=south] at (1.0472,1.62) {$\Gamma$};
\node[font=\scriptsize,anchor=south] at (4.1888,1.62) {$\Gamma$};
\draw[dashed,gray] (1.0472,0) -- (1.0472,1.62);
\draw[dashed,gray] (4.1888,0) -- (4.1888,1.62);
\node[font=\scriptsize,blue!70!black] at (5.6,0.45) {$\lambda_1$};
\node[font=\scriptsize,red!70!black] at (2.6,0.45) {$\lambda_2$};
\node[font=\scriptsize] at (2.6,2.15) {$\Omega_2=\{\lambda_1<\lambda_2\}$};
\node[font=\scriptsize] at (5.6,2.15) {$\Omega_1$};
\node[font=\scriptsize] at (0.45,2.15) {$\Omega_1$};
\end{tikzpicture}
\caption{Two boosted round cuts in $d=3$, rotated by $2\pi/3$, plotted as
$\sigma=1/\lambda$ against the angle (rapidity $0.7$). The regions where
each dominates are adjacent, with common boundary $\Gamma$ (two points).
Proposition~\ref{prop:sector-flux} needs a band between $\Omega_1$ and
$\Omega_2$ on which the cuts agree; in $d=2$ such a band is automatic.}
\label{fig:cross}
\end{figure}

Figure~\ref{fig:cross} shows the difference: two boosted round cuts in
$d=3$ cross at two points, while a sector-separated pair agrees on a band.

\begin{rem}[The corner step is not a consequence of increasing differences]
\label{rem:fd}
In finite dimensions, with a fixed probe $Y$, the function
$f(X)=I(X:Y)$ satisfies increasing differences for nested $X$ and $Y$.
For crossing arguments, $X=A\cup C$ and $X'=B\cup C$, one has
$f(X\cup X')+f(X\cap X')-f(X)-f(X')=I(A:Y|BC)-I(A:Y|C)$, which has no sign.
On random states of five qubits it ranges over $[-0.50,0.62]$
(Appendix~\ref{app:checks}). A rigorous corner step must therefore use
the structure of the vacuum near the light cone, not only general
entropy inequalities. In the argument of Casini, Test\'e and Torroba this
structure is the Markov property of the ultraviolet fixed point, which
lets one subtract the ultraviolet contribution while keeping strong
subadditivity~\cite{Casini:2016ifg}.
\end{rem}

\begin{prob}[Corner step] \tagC
\label{prob:corner}
For crossing cuts $\lambda_1,\lambda_2$ and $\epsilon>0$, let
$\lambda_j^\epsilon$ agree with $\min(\lambda_1,\lambda_2)$ on the band
$\{|\lambda_1-\lambda_2|<\epsilon\}$ and with $\lambda_j$ elsewhere. Find
hypotheses (for instance, an ultraviolet fixed point with the Markov
property on $N^+$, and convergence of the subtracted sector fluxes) under
which the sector inequality for $\lambda^\epsilon_j$ survives the limit
$\epsilon\to0$. Together with the convergence of wiggly cuts to round
ones~\cite[assumption (c)]{CHMY:2015}, this would give a rigorous entropic
$F$-theorem, and with the Markov subtraction an entropic $a$-theorem.
\end{prob}

Corollary~\ref{cor:band} shows that the limit in
Open problem~\ref{prob:corner} is not needed for the entropic theorems:
the boosted spheres can be perturbed so that every application of strong
subadditivity is to a band-separated pair. What remains is stated in
Section~\ref{sec:fluxes} (Open problem~\ref{prob:potential}).

\subsection{The wedge geometry in higher dimensions}

\begin{rem}[Strips, not spheres]
\label{rem:strip}
Kudler-Flam's construction lifts verbatim to the wedges $L_a$ and $R_b$
of Section~\ref{sec:setting}, but in $d\ge3$ the diamond between them is a
strip of width $r=\sqrt{ab}$ and infinite transverse area. The flux
supremum then grows with the transverse size of the probes, and only a
flux per unit transverse area can be finite. Formally, at a conformal
fixed point the strip entropy is $A_\perp(k\epsilon^{2-d}-\kappa_d\,r^{2-d})$.
The flux per unit area is
$\kappa_d[(ab)^{-(d-2)/2}-(Ab)^{-(d-2)/2}]$, and the wedge $c$-function per
unit area is
\[
C(r)=6a\,\partial_A(\cdot)\big|_{A=a}=3(d-2)\,\kappa_d\,r^{-(d-2)}
\]
(Appendix~\ref{app:checks}). It is non-increasing, as Kudler-Flam's
argument requires, but it is not constant at fixed points. The
dimensionless combination $r^{d-2}C(r)$, the strip coefficient, is not
controlled by the argument and is neither $F$ nor $a$. The wedge
mechanism in $d\ge3$ is a statement about strips and carries no
information on the $F$- or $a$-theorem.
\end{rem}
\section{The flux of nested balls}
\label{sec:nested}

A natural way to transfer the flux construction to balls is to compare
concentric diamonds. For $D_{R_1}\subset D_{R_2}$ and probes $Y$ of the
causal complement $D_{R_2}'$ put
\begin{equation}
\Delta_{R_1,R_2}(Y)=I(D_{R_1}:Y)-I(D_{R_2}:Y),\qquad
\cD(R_1,R_2)=\sup_Y\Delta_{R_1,R_2}(Y),
\label{eq:old-flux}
\end{equation}
and consider $F$- and $a$-functions defined as derivatives of $\cD$ with
respect to a parameter of the radius. This section shows that this
construction is degenerate, which is why the sector construction of
Section~\ref{sec:sectors} is needed. We use two mild properties of mutual
information.

\begin{itemize}
\item[(MC)] \emph{Clustering.} For every bounded region $O$, every probe
$Y$ and every spacelike vector $e$, $I(O:Y+\tau e)\to0$ as
$\tau\to\infty$.
\item[(MT)] \emph{Divergence at contact.} If probes $Y_n$ of $D_R'$
approach a point of the boundary of $D_R$, then
$I(D_R:Y_n)\to\infty$.
\end{itemize}
Both hold in free field theories and are expected in general; (MC)
follows, for instance, from a mass gap or from conformal invariance
together with the decay of correlations.

\begin{prop}[The nested-ball flux is degenerate] \tagN
\label{prop:degenerate}
Assume Hypotheses~\ref{hyp:net} and~\ref{hyp:split}, and let $R_1<R_2$.
\begin{enumerate}[label=\textup{(\alph*)}]
\item $\Delta_{R_1,R_2}(Y)\le0$ for every probe $Y$ of $D_{R_2}'$. Under
(MC), $\cD(R_1,R_2)=0$. Every function defined as a derivative of $\cD$
therefore vanishes identically.
\item Under (MT), the flux with the opposite sign is infinite:
$\sup_Y\bigl[I(D_{R_2}:Y)-I(D_{R_1}:Y)\bigr]=+\infty$.
\item For any probes $Y\subset D_{R_3}'$ the identity
$\Delta_{R_1,R_2}(Y)+\Delta_{R_2,R_3}(Y)=\Delta_{R_1,R_3}(Y)$ holds, but the
three suprema in~\eqref{eq:old-flux} are taken over the different sets
of probes of $D_{R_2}'$, $D_{R_3}'$ and $D_{R_3}'$, so the additivity
$\cD(R_1,R_2)+\cD(R_2,R_3)=\cD(R_1,R_3)$ does not follow.
\end{enumerate}
\end{prop}

\begin{proof}
(a) $\cA(D_{R_1})\subset\cA(D_{R_2})$, and restriction maps the product
reference state on $\cA(D_{R_2})\vee\cA(Y)$ to that on
$\cA(D_{R_1})\vee\cA(Y)$, so monotonicity of relative
entropy~\cite{Uhlmann:1977} gives $I(D_{R_1}:Y)\le I(D_{R_2}:Y)$. For a
probe $Y$ of $D_{R_2}'$, the base of $Y$ is a ball that does not contain
the origin, so there is a unit vector $e$ in the time-zero plane with
$x\cdot e>0$ on it. Then $|x+\tau e|\ge|x|$ on the base, so $Y+\tau e$ is
a probe of $D_{R_2}'$ for all $\tau\ge0$, and by (MC) both mutual
informations tend to $0$. Hence the supremum is $0$.
(b) For every probe $Y$ of $D_{R_2}'$, locality gives
$\cA(Y)\subset\cA(D_{R_2})'$, so
$I(D_{R_1}:Y)\le I\bigl(\cA(D_{R_1}):\cA(D_{R_2})'\bigr)$, which is finite
by Hypothesis~\ref{hyp:split}. By (MT) the first term is
unbounded. (c) The identity holds term by term; the suprema are over
different sets.
\end{proof}

Kudler-Flam's construction avoids both degeneracies. There the two
regions whose mutual informations are compared, $L_a\supset L_A$, are
nested in the other order relative to the probe region, and all three
lie at a fixed positive distance from one another: the probes of $R_b$
never approach $L_a$~\cite{KudlerFlam:2026,Rashkov:2026a}. In
Section~\ref{sec:sectors} the same is achieved on the light cone by
placing the regions in disjoint angular sectors.

The second problem concerns the fixed-point value. At a conformal fixed
point in $d=3$ the mutual information of the shell between $D_{R-\epsilon/2}$
and $D_{R+\epsilon/2}'$ has the form $c_1\,2\pi R/\epsilon-2F+o(1)$, with a
non-universal $c_1$~\cite{CHMY:2015}; in $d=4$ the universal term is a
logarithmic coefficient (Section~\ref{subsec:universal}).

\begin{prop}[No radial derivative isolates the universal term] \tagN, elementary
\label{prop:derivative}
\begin{enumerate}[label=\textup{(\alph*)}]
\item Let $G(R)=\alpha R+\beta$ with constants $\alpha,\beta$. For every
differentiable reparametrisation $\rho=\rho(R)$ with $\rho'\ne0$,
$dG/d\rho=\alpha/\rho'(R)$ does not depend on $\beta$, while
$RG'(R)-G(R)=-\beta$.
\item Let $G(R)=\alpha R^2+2s\log R+\beta$. Then $RG'(R)=2\alpha R^2+2s$
depends on $\alpha$, while $R^2G''(R)-RG'(R)=-4s$.
\end{enumerate}
\end{prop}

\begin{proof}
Direct computation (Appendix~\ref{app:checks}).
\end{proof}

In $d=3$ the universal constant $F$ is therefore reached by the
combination $RS'-S$ of Casini and Huerta~\cite{Casini:2012pa}, not by a
first derivative; in $d=4$ the universal logarithmic coefficient needs the
second-order combination $R^2S''-RS'$, which is the form in which Casini,
Test\'e and Torroba obtain the $a$-theorem~\cite{Casini:2016ifg}. A first
derivative returns the universal term only in $d=2$, where there is no
area term and $S=\frac c3\log R+\text{const}$. In particular, independently
of Proposition~\ref{prop:degenerate}, no derivative of $\cD$ with respect
to a reparametrisation of the radius equals $F$ at fixed points.

The third problem concerns conditional expectations, which are needed to
define cocycles of the form $(D\omega:D\,\omega\circ E)_t$ for pairs of
wedges.

\begin{prop}[No vacuum-preserving expectation onto an entangled factor] \tagN, elementary
\label{prop:no-expectation}
Let $\cX$ and $\cY$ be commuting von Neumann algebras on $\cH$, with $\cY$
a factor, and let $\omega$ be a state on $\cX\vee\cY$. If
$E:\cX\vee\cY\to\cY$ is a conditional expectation with $\omega\circ E=\omega$,
then $\omega(xy)=\omega(x)\omega(y)$ for all $x\in\cX$, $y\in\cY$. In
particular, for spacelike separated wedges $L_a$ and $R_b$ there is no
vacuum-preserving conditional expectation from $\cA(L_a)\vee\cA(R_b)$
onto $\cA(R_b)$.
\end{prop}

\begin{proof}
A conditional expectation is $\cY$-bimodular. For $x\in\cX$ and $y\in\cY$,
$yE(x)=E(yx)=E(xy)=E(x)y$, so $E(x)\in\cY\cap\cY'=\C\mathbf1$, and
$E(x)=\omega(E(x))\mathbf1=\omega(x)\mathbf1$. Hence
$\omega(xy)=\omega(E(xy))=\omega(E(x)y)=\omega(x)\omega(y)$. For the
wedges, suppose $\omega(xy)=\omega(x)\omega(y)$ and let $x\in\cA(L_a)$ with
$\omega(x)=0$. Then $\ip{x^*\Omega}{y\Omega}=0$ for all $y\in\cA(R_b)$.
Since $\cA(R_b)\Omega$ is dense by the Reeh--Schlieder theorem,
$x^*\Omega=0$, and since $\Omega$ is separating, $x=0$. So
$\cA(L_a)=\C\mathbf1$, which is false.
\end{proof}

Takesaki's theorem does not provide such an expectation: the modular
group of the vacuum on $\cA(L_a)\vee\cA(R_b)$ is not the boost, and by
Proposition~\ref{prop:no-expectation} it does not preserve $\cA(R_b)$.
The Connes--Radon--Nikodym cocycle $(D\omega:D\,\omega\circ E)_t$, and
any class built from it, is therefore undefined for this pair.
\section{Fixed-point values}
\label{sec:fixed}

\subsection{Universal terms in every dimension}
\label{subsec:universal}

For a conformal field theory in $d$ dimensions, the vacuum entanglement
entropy of a ball of radius $R$ with a short-distance cutoff $\epsilon$
contains non-universal power-law terms and one universal
term~\cite{Casini:2011cmp,Myers:2010,Solodukhin:2008}:
\[
S_{\rm univ}=\begin{cases}
(-1)^{\frac d2-1}\,4a^*_d\,\log(R/\epsilon), & d\ \text{even},\\[1mm]
(-1)^{\frac{d-1}2}\,F_d, & d\ \text{odd},
\end{cases}
\]
where $a^*_d$ is proportional to the coefficient of the Euler density in
the trace anomaly and $F_d=-\log|Z_{S^d}|$. For $d=2$ this is
$\frac c3\log(R/\epsilon)$ with $a^*_2=c/12$; for $d=3$ it is $-F$; for
$d=4$ it is $-4a\log(R/\epsilon)$. Whether
$a^*_d$ and $F_d$, or the interpolating quantity
$\tilde F=\sin(\pi d/2)\log Z_{S^d}$~\cite{GiombiKlebanov:2015}, decrease
under renormalisation group flow for $d\ge5$ is open.

\subsection{The finite-index bound in every dimension}

In $d=2$ the fixed-point value of the entropic $c$-function is the
coefficient $\kappa$ of a logarithm. The proof of $\kappa=c/6$ in the
companion paper~\cite[Sec.~8]{Rashkov:2026a} used three
properties: additivity under tensor products, invariance under
finite-index inclusions, and one exactly solved base case, the free
fermion of Longo and Xu~\cite{LongoXu:2018}. We test each property in higher $d$.

\begin{prop}[Finite index] \tagN; for $d=2$ see~\cite{KudlerFlam:2026,Rashkov:2026a}
\label{prop:index}
Let $\cB\subset\cA$ be nets on the same vacuum Hilbert space with
$\cB(O)\subset\cA(O)$, and let $O_1,O_2$ be regions for which
$(\cA(O_1),\cA(O_2))$ is split and there are vacuum-preserving conditional
expectations $E_j:\cA(O_j)\to\cB(O_j)$ with Pimsner--Popa constant
$[\cA:\cB]^{-1}$. Then
\[
0\le I_\cA(O_1:O_2)-I_\cB(O_1:O_2)\le2\log[\cA:\cB].
\]
For $\cB=\cA^G$, the fixed points of a finite group $G$ of internal
symmetries, the hypotheses hold for all regions, with
$E_j=|G|^{-1}\sum_g\alpha_g$ and $[\cA:\cB]=|G|$. Mutual information is
additive under tensor products, $I_{\cA\otimes\cC}=I_\cA+I_\cC$.
\end{prop}

\begin{proof}
The proof of~\cite[Prop.~8.2(b)]{Rashkov:2026a} uses no geometry:
$E=E_1\otimes E_2$ is a conditional expectation onto
$\cB(O_1)\vee\cB(O_2)$ that preserves the product reference state and
satisfies $E\ge[\cA:\cB]^{-2}\mathrm{id}$, so the chain rule gives
$I_\cA=S(\omega\|\omega\circ E)+I_\cB$ with
$0\le S(\omega\|\omega\circ E)\le2\log[\cA:\cB]$. For a finite group
acting by outer automorphisms, averaging has Pimsner--Popa constant
$|G|^{-1}$. Additivity is that of relative entropy for product states.
The vacuum is not cyclic for $\cB(O_j)$, so the existence of $E_j$ is
consistent with input~(e) of Section~\ref{subsec:inputs}.
\end{proof}

In the language of the companion papers, the difference
$I_\cA-I_\cB=S(\omega\|\omega\circ E)$ is the Petz derivative of the CRN
cocycle $(D\omega:D\,\omega\circ E)_t$ of the conditional expectation. It is
bounded, and it vanishes exactly when that cocycle is trivial.

\subsection{Fixed-point values from the shell geometry}

Let $\cA$ be a conformal net in $d$ dimensions and $B_\rho$ the diamond
of a ball of radius $\rho$. Following Casini, Huerta, Myers and
Yale~\cite{CHMY:2015}, consider
$I_\cA(R,\epsilon)=I\bigl(B_{R-\epsilon/2}:(B_{R+\epsilon/2})'\bigr)$, a
function of $R/\epsilon$ by scale invariance. We assume the expansion
\[
I_\cA(R,\epsilon)=P_\cA(R/\epsilon)+2s_\cA\log(R/\epsilon)+q_\cA+o(1)
\qquad(\epsilon\to0),
\]
with $P_\cA$ a polynomial without constant term, and define
$\sS(\cA)=s_\cA$ and, for odd $d$, $\sF(\cA)=-q_\cA/2$. In $d=3$,
$I=c_1\,2\pi R/\epsilon-2F+\dots$ and $\sF$ is the $F$ of the
$F$-theorem~\cite{CHMY:2015}. In $d=4$, $\sS$ is the logarithmic coefficient of
the entanglement entropy of a sphere, equal to $-4a$ when it agrees with
the anomaly.

\begin{cor}[Fixed-point values and finite index] \tagN
\label{cor:F-index}
Assume the expansion for the nets involved.
\begin{enumerate}[label=\textup{(\alph*)}]
\item $P$, $s$ and $q$ are additive under tensor products. If $\cB\subset\cA$
satisfies Proposition~\ref{prop:index} for balls and ball complements,
then $P_\cA=P_\cB$ and $\sS(\cA)=\sS(\cB)$. In even $d$ the logarithmic
coefficient is therefore a finite-index invariant, like $\kappa$ in $d=2$.
\item In odd $d$, under the same hypothesis,
\[
0\le\sF(\cB)-\sF(\cA)\le\log[\cA:\cB].
\]
\item For $\cB=\cA^G$ with $G$ finite,
$\sF(\cA^G)=\sF(\cA)+\tfrac12\log|G|$.
\end{enumerate}
\end{cor}

\begin{proof}
(a) Additivity is Proposition~\ref{prop:index}. The difference
$I_\cA-I_\cB$ is bounded by Proposition~\ref{prop:index}, uniformly in
$R/\epsilon$, so the polynomial and logarithmic parts of the two
expansions agree. (b) The constant terms then satisfy
$0\le q_\cA-q_\cB\le2\log[\cA:\cB]$. (c) Casini, Huerta, Mag\'an and
Pontello show that for touching regions
$I_\cA-I_{\cA^G}\to\log|G|$, by matching lower and upper
bounds~\cite[Sec.~3]{CHMP:SS}. The shell geometry is such a limit, so
$q_\cA-q_{\cA^G}=\log|G|$.
\end{proof}

\begin{rem}[The same constant in $d=2$]
Longo and Xu find, for a finite-index subnet $\cB$ of free fermions in
$d=2$, a constant term $-\tfrac12\log\mu_\cB$ in the mutual information of
nearly touching intervals, where $\mu_\cB$ is the global
index~\cite[Thm.~4.2]{LongoXu:2018}. In $d=2$ this term sits below the logarithm and
does not affect $\kappa$. In $d=3$ the corresponding term is the universal
quantity itself. This is the structural reason why the method that proves
$\kappa=c/6$ does not determine $F$.
\end{rem}

\begin{rem}[Which $F$]
\label{rem:whichF}
With the usual normalisation, gauging a finite group $G$ of a
three-dimensional CFT $T$ divides the three-sphere partition function by
$|G|$: on $S^3$ only the trivial flat bundle contributes, with automorphism
group $G$. So $F_{S^3}(T/G)=F_{S^3}(T)+\log|G|$, while the local
observables of $T/G$ form the net $\cA^G$, with
$\sF(\cA^G)=\sF(\cA)+\frac12\log|G|$. If $\sF=F_{S^3}$ for $T$, the two
quantities therefore differ by $\frac12\log|G|$ for $T/G$. The entropic
$F$-theorem is a statement about $\sF$ of local nets, and its fixed-point
values should be stated in that form. This is the $d=3$
counterpart of the Maxwell mismatch below.
\end{rem}

\begin{rem}[Maxwell field] \tagE
\label{rem:maxwell}
For the free Maxwell field in $d=4$, the logarithmic coefficient of the
sphere entropy computed from mutual information of concentric spheres is
$-16/45$, whereas the trace anomaly gives $-31/45$~\cite{CH:Maxwell}. The
logarithmic term also differs between the free Maxwell field and a Maxwell
field coupled to heavy charges~\cite{CHMP:Maxwell}. So $\sS$ need not equal
$-4a$. The mismatch is not a finite-index effect, which by
Corollary~\ref{cor:F-index}(a) cannot change $\sS$; it is attributed to
the incompleteness of the free Maxwell theory~\cite{CHMP:Maxwell}. An
entropic $a$-theorem, such as that of Casini, Test\'e and
Torroba~\cite{Casini:2016ifg}, compares the entropic coefficients.
\end{rem}

\subsection{No base case}

In $d=2$ the base case was rigorous: Longo and Xu computed the mutual
information of the free fermion net in closed form~\cite{LongoXu:2018}, and lattice
nets reduce to it through finite-index inclusions. In $d\ge3$ we know of
no rigorous computation of $\sF$ or $\sS$ for any net, including free
fields. The values $F=\frac{\log2}8-\frac{3\zeta(3)}{16\pi^2}\approx0.0638$
for a conformally coupled scalar and
$F=\frac{\log2}4+\frac{3\zeta(3)}{8\pi^2}\approx0.2190$ for a Dirac fermion
come from the three-sphere partition function~\cite{KPS:2011}; their
identification with $\sF$ rests on~\cite{CHMY:2015} and numerical work. There is
also no analogue of the lattice construction: apart from free fields, their
orbifolds and tensor products, no local nets in $d\ge3$ are available to
which finite-index arguments could be applied. Table~\ref{tab:fixed}
summarises the situation by dimension.

\begin{table}[ht]
\centering\small
\renewcommand{\arraystretch}{1.2}
\begin{tabular}{@{}>{\raggedright\arraybackslash}p{0.07\textwidth}>{\raggedright\arraybackslash}p{0.2\textwidth}>{\raggedright\arraybackslash}p{0.26\textwidth}>{\raggedright\arraybackslash}p{0.36\textwidth}@{}}
\toprule
$d$ & universal term & finite index & status of ``value $=$ central charge''\\
\midrule
2 & $\kappa$, logarithm & invariant & proved for lattice, framed and related nets~\cite{Rashkov:2026a}\\
3 & $\sF$, constant & shifts by $\le\log[\cA:\cB]$; $\tfrac12\log|G|$ for orbifolds & no rigorous base case; differs from $F_{S^3}$ for gauged theories\\
4 & $\sS$, logarithm & invariant & no rigorous base case; $\ne-4a$ for Maxwell\\
\bottomrule
\end{tabular}
\caption{Fixed-point values of the entropic functions by dimension.}
\label{tab:fixed}
\end{table}
\section{Cohomological structures}
\label{sec:cohomology}

We record which cohomological structures carry content in higher
dimensions, and which are not available.

\subsection{What carries content}

\paragraph{Entanglement classes and CRN cocycles.} The cocycles that carry
information are the entanglement cocycles
$(D\omega:D(\omega_\cX\otimes\omega_\cY))_t$ of split pairs and their
classes in the nonabelian cohomology of the modular flow with
coefficients in the local unitary group~\cite{Rashkov:2026wmw},
\cite[Sec.~9.1]{Rashkov:2026a}. Mutual information is their Petz
derivative, and increasing differences (input~(a) of
Section~\ref{subsec:inputs}) is the statement that the Petz derivative
decreases when the cocycle is restricted. Nothing in this depends on the
dimension.

\paragraph{The Markov property.} The vacuum of any quantum field theory
restricted to regions with edges on a null plane, and the vacuum of a
conformal field theory restricted to regions with edges on a light cone,
saturate strong subadditivity~\cite{CTT:null,CTT:all}. In terms of
mutual information this is the vanishing of a conditional mutual
information, that is, equality in input~(a). By Petz's sufficiency
theorem~\cite{Petz:1986b} and input~(d), equality holds exactly when the
entanglement cocycle of the larger pair lies in the algebra generated by
the smaller one. The Markov property is therefore a factorisation of
CRN cocycles. This is the form in which modular theory enters the entropic
$a$-theorem~\cite{Casini:2016ifg}: the ultraviolet contribution is
subtracted using a factorisation of cocycles at the fixed point, while
strong subadditivity is kept for the flow. Making this rigorous is part
of Open problem~\ref{prob:potential}.

\paragraph{Finite index.} By the proof of Proposition~\ref{prop:index},
$I_\cA-I_\cB=S(\omega\|\omega\circ E)$, the Petz derivative of the CRN
cocycle $(D\omega:D\,\omega\circ E)_t$ of the conditional expectation onto
the subnet. In even $d$ this cocycle does not affect the universal
coefficient; in odd $d$ its Petz derivative, in the limit of touching
regions, is twice the shift of $\sF$ (Corollary~\ref{cor:F-index}). For
orbifolds it equals $\log|G|$~\cite{CHMP:SS}. This is the one place
where a cocycle invariant of an inclusion enters a fixed-point value.

\subsection{What is not available}

\paragraph{Cocycles of expectations onto a wedge.} A cocycle
$(D\omega:D\,\omega\circ E)_t$ requires a vacuum-preserving conditional
expectation $E$. There is none from the algebra $\cA(L_a)\vee\cA(R_b)$ of
two spacelike wedges onto $\cA(R_b)$
(Proposition~\ref{prop:no-expectation}), and none for a proper half-sided
modular inclusion (input~(e) of Section~\ref{subsec:inputs}). Cocycles and
classes of this type are therefore not available in the wedge and ball
geometries of the entropic theorems; the expectations that do exist are
those onto subnets of finite index, which enter through
Corollary~\ref{cor:F-index}. Moreover, in a conformal theory
$I(L_a:R_b)=\infty$ when the wedges share a null boundary at
infinity~\cite[Rem.~2.2]{Rashkov:2026a}, so this mutual information has no
constant term to identify with a central charge.

\paragraph{Cyclic cohomology.} The relative cyclic cohomology of the local
type III algebras does not detect the inclusions of
interest~\cite[Prop.~9.3]{Rashkov:2026a}, the positive cone of the relative
cyclic complex is $\{0\}$~\cite[Prop.~9.4]{Rashkov:2026a}, and the natural
transgression map is the identity in degree $0$ and does not square to
zero~\cite[Rem.~9.5]{Rashkov:2026a}. Differential forms of elements of a von
Neumann algebra require a differential calculus that is not available,
and pairings of cyclic classes with entanglement classes are not defined.
We know of no cohomological invariant of this kind that determines $F$ or
$a$; the relation between index and fixed-point values that can be proved
is Corollary~\ref{cor:F-index}.
\section{The entropic theorems as lattice inequalities on the light cone}
\label{sec:lattice}

The entropic proofs of the $F$- and $a$-theorems apply strong
subadditivity to many boosted spheres whose edges lie on a common light
cone, and end with an inequality for the entropy of round
spheres~\cite{Casini:2012pa,CHMY:2015,Casini:2016ifg}. In this section we
isolate what that argument uses. It is a statement about submodular
functionals on the lattice of cone cuts, and its conclusion is that the
value of such a functional on round spheres is a concave function of the
area of the sphere. The $c$-, $F$- and $a$-theorems are the cases $d=2,3,4$
of this statement; for $d\ge5$ it constrains a non-universal coefficient
only. We then show that the crossings of
Proposition~\ref{prop:cross} can be removed from the argument altogether,
so that strong subadditivity is never needed for regions with null
corners. Section~\ref{sec:fluxes} expresses the remaining hypotheses in
terms of the sector fluxes of Section~\ref{sec:sectors}.

\subsection{The lattice of cone cuts}
\label{subsec:lattice}

Let $\mathcal C$ be the set of cone cuts of Section~\ref{subsec:cone},
that is, of continuous functions $\lambda:S^{d-2}\to(0,\infty)$, ordered
pointwise. With $\lambda\vee\mu=\max(\lambda,\mu)$ and
$\lambda\wedge\mu=\min(\lambda,\mu)$, $\mathcal C$ is a distributive
lattice. For $\lambda\in\mathcal C$ let
$\Sigma_\lambda=\{r(1,\Omega):0\le r\le\lambda(\Omega)\}\subset N^+$ be the
part of the cone below the cut, so that $D_\lambda=\Sigma_\lambda''$ and
\[
\Sigma_{\lambda\vee\mu}=\Sigma_\lambda\cup\Sigma_\mu ,\qquad
\Sigma_{\lambda\wedge\mu}=\Sigma_\lambda\cap\Sigma_\mu .
\]
A Lorentz transformation $\Lambda$ fixing the origin acts by
$\lambda\mapsto\lambda^\Lambda$ (Lemma~\ref{lem:cone}(b)); since
$k_\Lambda>0$, this action preserves the order, $\vee$ and $\wedge$.
Strong subadditivity for the regions $\Sigma_\lambda,\Sigma_\mu$ of the
null surface $N^+$ reads, formally,
$S(\lambda\vee\mu)+S(\lambda\wedge\mu)\le S(\lambda)+S(\mu)$.

\begin{defn}
\label{def:lattice}
Let $\Phi:\mathcal C\to\R$.
\begin{enumerate}[label=\textup{(\alph*)}]
\item $\Phi$ is \emph{submodular} if
$\Phi(\lambda\vee\mu)+\Phi(\lambda\wedge\mu)\le\Phi(\lambda)+\Phi(\mu)$ for
all $\lambda,\mu$, and a \emph{valuation} if equality holds.
\item Two cuts are \emph{band-separated} if the closures of
$\{\lambda>\mu\}$ and $\{\lambda<\mu\}$ are disjoint; equivalently, every
point of $S^{d-2}$ has a neighbourhood on which $\lambda\ge\mu$ or
$\lambda\le\mu$. Then $\lambda$ and $\mu$ coincide on a neighbourhood of
every point where they cross over, and $\lambda\vee\mu$, $\lambda\wedge\mu$
have no corners that $\lambda$ and $\mu$ do not have. $\Phi$ is
\emph{band-submodular} if the inequality in (a) holds for band-separated
pairs.
\item $\Phi$ is \emph{Lorentz invariant} if $\Phi(\lambda^\Lambda)=\Phi(\lambda)$
for every Lorentz transformation fixing the origin. We write
$\phi(\rho)=\Phi(\rho)$ for its value on the round cut $\lambda\equiv\rho$.
\item For continuous $G:(0,\infty)\to\R$, the \emph{zeroth-order valuation}
$V_G(\lambda)=\int_{S^{d-2}}G(\lambda(\Omega))\,d\Omega$ is a valuation.
\end{enumerate}
\end{defn}

For $d=2$ the sphere $S^0$ is discrete and every pair of cuts is
band-separated.

\begin{lem}[Sorting] \tagN
\label{lem:sorting}
Let $\lambda_1,\dots,\lambda_N\in\mathcal C$, and let
$\lambda^{(k)}(\Omega)$ be the $k$-th largest of
$\lambda_1(\Omega),\dots,\lambda_N(\Omega)$. Then
$\lambda^{(k)}=\bigvee_{|I|=k}\bigwedge_{i\in I}\lambda_i\in\mathcal C$, and
every comparator network that sorts $N$ numbers (for instance odd--even
transposition sort), with each comparator acting on cuts by
$(\lambda,\mu)\mapsto(\lambda\vee\mu,\lambda\wedge\mu)$, outputs
$\lambda^{(1)},\dots,\lambda^{(N)}$. If $\Phi$ is submodular, or
band-submodular and every comparator of the network acts on a
band-separated pair, then
\begin{equation}
\sum_{i=1}^N\Phi(\lambda_i)\ \ge\ \sum_{k=1}^N\Phi(\lambda^{(k)}) .
\label{eq:sorting}
\end{equation}
\end{lem}

\begin{proof}
The formula for $\lambda^{(k)}$ holds pointwise. The comparators act
pointwise and the network sorts every input, so at each $\Omega$ its
outputs are the sorted values. Each comparator replaces
$\Phi(\lambda)+\Phi(\mu)$ by $\Phi(\lambda\vee\mu)+\Phi(\lambda\wedge\mu)$,
which is not larger.
\end{proof}

For $d=2$ and $N=2$, \eqref{eq:sorting} is the strong-subadditivity step of
Casini and Huerta for two boosted intervals~\cite{Casini:2004bjb}. In
$d=3$ and $d=4$ the constructions of~\cite{Casini:2012pa,CHMY:2015,Casini:2016ifg}
apply strong subadditivity iteratively to $N$ boosted spheres;
\eqref{eq:sorting} is the inequality they reach, and their ``wiggly
spheres'' are the pointwise order statistics $\lambda^{(k)}$.
Lemma~\ref{lem:sorting} makes explicit that only the lattice structure is
used, and Section~\ref{subsec:nocorners} shows that the comparators can be
chosen band-separated.

\subsection{Order statistics of boosted spheres}
\label{subsec:orderstat}

Fix $\rho>0$ and a rapidity $\eta\ge0$, and put
$h_\eta(u)=(\cosh\eta-\sinh\eta\,u)^{-1}$. By Lemma~\ref{lem:cone}(b) the
boosts of the round cut $\rho$ are the cuts $\lambda_n(\Omega)=\rho\,h_\eta(n\cdot\Omega)$,
$n\in S^{d-2}$. Let $\mu_d$ be the law of $u=n\cdot\Omega$ for $\Omega$
uniform on $S^{d-2}$: for $d\ge3$ it has density proportional to
$(1-u^2)^{(d-4)/2}$ on $[-1,1]$, and $\mu_2=\frac12(\delta_1+\delta_{-1})$.
Write $\mathbb E_d$ for the expectation and $q_d(p)$ for the upper
quantile, $\mu_d\bigl((q_d(p),1]\bigr)=p$.

\begin{lem}[Boosted spheres] \tagN, elementary
\label{lem:boosted}
\begin{enumerate}[label=\textup{(\alph*)}]
\item $\mathbb E_d[h_\eta^{\,d-2}]=1$ for all $\eta$.
\item $\mathbb E_d[h_\eta]-1=-\frac{(d-3)\,\eta^2}{2(d-1)}+O(\eta^4)$,
$\mathbb E_d[(h_\eta-1)^2]=\frac{\eta^2}{d-1}+O(\eta^4)$,
$\mathbb E_d[(h_\eta^{\,d-2}-1)^2]=\frac{(d-2)^2\eta^2}{d-1}+O(\eta^4)$ and
$\mathbb E_d[(h_\eta^{\,d-2}-1)^3]=O(\eta^4)$.
\item Let $d\ge3$ and let $n_1,n_2,\dots\in S^{d-2}$ have spherical-cap
discrepancy $D_N\to0$ (independent uniform directions have this property
almost surely). Let $\lambda^{(k)}$ be the order statistics of
$\lambda_{n_1},\dots,\lambda_{n_N}$ and
$\rho_k=\rho\,h_\eta\bigl(q_d(\tfrac{k-1/2}N)\bigr)$. Then
$\max_k\sup_\Omega|\lambda^{(k)}(\Omega)-\rho_k|\to0$ as $N\to\infty$.
\end{enumerate}
\end{lem}

\begin{proof}
(a) The edge of $\lambda_n$ is the image of the round sphere of radius
$\rho$ under a boost, which is an isometry, and its area is
$\int\lambda_n^{d-2}d\Omega$ by Lemma~\ref{lem:cone}(a). Hence
$\rho^{d-2}\int h_\eta(n\cdot\Omega)^{d-2}d\Omega=\rho^{d-2}\,|S^{d-2}|$.
(b) Since $\mu_d$ is symmetric and $h_{-\eta}(u)=h_\eta(-u)$, the
expectations are even in $\eta$. Expand
$h_\eta=1+\eta u+\eta^2(u^2-\frac12)+O(\eta^3)$ and use $\mathbb E_du=0$,
$\mathbb E_du^2=1/(d-1)$; for the third moment, $\mathbb E_du^3=0$.
(c) For fixed $\Omega$ and $t$, $n_i\cdot\Omega>t$ exactly when $n_i$ lies
in a cap, so the fraction of $i$ with $n_i\cdot\Omega>t$ differs from
$\mu_d((t,1])$ by at most $D_N$, uniformly in $\Omega$ and $t$. Hence the
$k$-th largest value $u^{(k)}(\Omega)$ satisfies
$|\mu_d((u^{(k)}(\Omega),1])-\frac{k-1/2}N|\le D_N+\frac1N$. The distribution
function of $\mu_d$ is continuous and strictly increasing, so
$u^{(k)}(\Omega)\to q_d(\frac{k-1/2}N)$ uniformly in $k$ and $\Omega$, and
$h_\eta$ is uniformly continuous on $[-1,1]$.
\end{proof}

\subsection{Averaging, and concavity in the area}
\label{subsec:averaging}

We consider functionals with the following properties.
\begin{enumerate}[label=(L\arabic*)]
\item $\Phi$ is submodular (band-submodularity suffices; see
Corollary~\ref{cor:band}).
\item $\Phi$ is Lorentz invariant.
\item There is a continuous $G$ such that $\hat\Phi=\Phi-V_G$ is continuous
in the supremum norm at the boosted round cuts, uniformly for $\rho$ and
$\eta$ in compact sets: for every compact $K\subset(0,\infty)\times[0,\infty)$,
\[
\sup\Bigl\{|\hat\Phi(\lambda)-\hat\Phi(\lambda_n)|:\ (\rho,\eta)\in K,\ n\in S^{d-2},\
\|\lambda-\lambda_n\|_\infty\le\delta\Bigr\}\to0\qquad(\delta\to0).
\]
\end{enumerate}
Condition (L3) is the assumption that wiggly spheres can be replaced by
round ones~\cite[assumption (c)]{CHMY:2015}, stated modulo zeroth-order
valuations. These cancel exactly in~\eqref{eq:sorting}, since at every
$\Omega$ the inputs and the outputs of a sorting network take the same
values. Area terms $\propto\int\lambda^{d-2}d\Omega/\epsilon^{d-2}$ are of
this form.

\begin{thm}[Averaging] \tagN
\label{thm:averaging}
Let $\Phi$ satisfy \textup{(L1)--(L3)}. Then $\phi$ is continuous and
\begin{equation}
\phi(\rho)\ \ge\ \mathbb E_d\bigl[\phi(\rho\,h_\eta)\bigr]\qquad\text{for all }\rho>0,\ \eta\ge0 .
\label{eq:averaging}
\end{equation}
\end{thm}

\begin{proof}
For $d=2$ take $N=2$ and $n=\pm1$: the two boosted cuts are
$(\rho e^{\pm\eta},\rho e^{\mp\eta})$, their maximum and minimum are the round
cuts $\rho e^{\eta}$ and $\rho e^{-\eta}$, and \eqref{eq:sorting} with
(L2) gives $2\phi(\rho)\ge\phi(\rho e^\eta)+\phi(\rho e^{-\eta})$.
Let $d\ge3$. Continuity of $\phi$ follows from (L3) with $\eta=0$ and the
continuity of $G$. Apply \eqref{eq:sorting} to
$\lambda_{n_1},\dots,\lambda_{n_N}$ as in Lemma~\ref{lem:boosted}(c), and
subtract $\sum_iV_G(\lambda_{n_i})=\sum_kV_G(\lambda^{(k)})$ from both sides:
\[
\sum_i\hat\Phi(\lambda_{n_i})\ \ge\ \sum_k\hat\Phi(\lambda^{(k)}) .
\]
By Lemma~\ref{lem:boosted}(c) and (L3),
$\frac1N\sum_k[\hat\Phi(\lambda^{(k)})-\hat\Phi(\rho_k)]\to0$. By (L2),
$\hat\Phi(\lambda_{n_i})=\phi(\rho)-V_G(\lambda_{n_i})$, and
$V_G(\lambda_{n_i})=|S^{d-2}|\,\mathbb E_d[G(\rho h_\eta)]$ for every $i$.
The averages $\frac1N\sum_k\phi(\rho_k)$ and
$\frac1N\sum_kV_G(\rho_k)=|S^{d-2}|\frac1N\sum_kG(\rho_k)$ are Riemann sums of
continuous functions of $p\in[0,1]$, composed with the continuous quantile
$q_d$, and converge to $\mathbb E_d[\phi(\rho h_\eta)]$ and
$|S^{d-2}|\,\mathbb E_d[G(\rho h_\eta)]$. The $G$-terms cancel in the limit,
and \eqref{eq:averaging} follows.
\end{proof}

\begin{thm}[Concavity in the area] \tagN
\label{thm:concavity}
Let $d\ge3$, let $\phi:(0,\infty)\to\R$ be continuous, and put
$v=\rho^{d-2}$, $\tilde\phi(v)=\phi(v^{1/(d-2)})$. Then \eqref{eq:averaging}
holds for all $\rho$ and $\eta$ if and only if $\tilde\phi$ is concave. If
$\phi\in C^2$, this is equivalent to
\begin{equation}
\rho\,\phi''(\rho)-(d-3)\,\phi'(\rho)\le0 ,
\label{eq:local-ineq}
\end{equation}
that is, to $\rho^{3-d}\phi'(\rho)$ being non-increasing. For $d=2$,
\eqref{eq:averaging} holds if and only if $x\mapsto\phi(e^x)$ is concave.
\end{thm}

\begin{proof}
If $\tilde\phi$ is concave, Jensen's inequality and
Lemma~\ref{lem:boosted}(a) give
$\mathbb E_d[\phi(\rho h_\eta)]=\mathbb E_d[\tilde\phi(vh_\eta^{d-2})]\le\tilde\phi(v)$.
Conversely, let \eqref{eq:averaging} hold. For $\psi\in C_c^\infty(\R)$,
$\psi\ge0$, $\int\psi=1$, the function
$\tilde\phi_\psi(v)=\int\tilde\phi(ve^t)\psi(t)\,dt$ is smooth and satisfies
\eqref{eq:averaging}, because \eqref{eq:averaging} holds at every $v e^t$.
Put $H=h_\eta^{d-2}$. Since $\mathbb E_d[H]=1$ exactly,
Lemma~\ref{lem:boosted}(b) and Taylor's theorem give
\[
0\le\tilde\phi_\psi(v)-\mathbb E_d[\tilde\phi_\psi(vH)]
=-\frac{(d-2)^2\eta^2}{2(d-1)}\,v^2\,\tilde\phi_\psi''(v)+O(\eta^4),
\]
so $\tilde\phi_\psi''\le0$. As $\psi$ concentrates at $0$,
$\tilde\phi_\psi\to\tilde\phi$ pointwise, and a pointwise limit of concave
functions is concave. For $\phi\in C^2$,
$\tilde\phi'(v)=\rho^{3-d}\phi'(\rho)/(d-2)$, which gives
\eqref{eq:local-ineq}. For $d=2$, $h_\eta=e^{\pm\eta}$ with probability
$\frac12$, and \eqref{eq:averaging} is midpoint concavity of
$x\mapsto\phi(e^x)$, which for continuous functions is concavity.
\end{proof}

The concavity of $\tilde\phi$ is equivalent to the monotonicity of a
Legendre-type function. For $d\ge3$ put
\begin{equation}
\cF_d(\rho)=v\,\tilde\phi'(v)-\tilde\phi(v)=\frac{\rho\,\phi'(\rho)}{d-2}-\phi(\rho),
\label{eq:Fd}
\end{equation}
with one-sided derivatives if $\phi$ is not differentiable. Then
$d\cF_d=v\,d\tilde\phi'$, so $\tilde\phi$ is concave if and only if
$\cF_d$ is non-increasing. For $d=3$, $\cF_3=\rho\phi'-\phi$ is the
$F$-function of Casini and Huerta.

\begin{cor}[The $c$-, $F$- and $a$-theorems in lattice form]
\tagE~\cite{Casini:2004bjb,Casini:2012pa,Casini:2016ifg}; the derivation
from Theorem~\ref{thm:concavity} is \tagN
\label{cor:dims}
Let $\Phi$ satisfy \textup{(L1)--(L3)}.
\begin{enumerate}[label=\textup{(\alph*)}]
\item $d=2$: $\rho\,\phi'(\rho)$ is non-increasing.
\item $d=3$: $\phi$ is concave and $\cF_3=\rho\phi'-\phi$ is
non-increasing. If $\phi(\rho)\to-F_{\rm UV}$ as $\rho\to0$ and
$\phi(\rho)-\mu'\rho\to-F_{\rm IR}$ as $\rho\to\infty$, then
$\cF_3(\rho)\to F_{\rm UV}$ and $\cF_3(\rho)\to F_{\rm IR}$ at the two ends,
so $F_{\rm UV}\ge F_{\rm IR}$.
\item $d=4$: let $\phi=s-s_{\rm UV}$, where $s_{\rm UV}(\rho)=\mu\rho^2-4a_{\rm UV}\log\rho+b$
is the round-sphere entropy of the ultraviolet fixed point. If
$\phi=o(v)$ as $v\to0$ and $\phi=\delta\mu\,v-2\Delta a\log v+b'+o(1)$ as
$v\to\infty$, then $\delta\mu\le0$ and $\Delta a=a_{\rm IR}-a_{\rm UV}\le0$.
For $\phi\in C^2$, concavity is the statement
\begin{equation}
a(\rho):=\frac{\rho^2s''(\rho)-\rho\,s'(\rho)}8\ \le\ a_{\rm UV}\qquad\text{for all }\rho ,
\label{eq:a-of-rho}
\end{equation}
since $a(\rho)-a_{\rm UV}=\frac{v^2}2\tilde\phi''(v)$.
\item $d\ge5$: with $\phi$ as in (c), if $\phi=o(v)$ as $v\to0$ and
$\phi=\delta\mu_{d-2}\,v+\delta\mu_{d-4}\,v^{\frac{d-4}{d-2}}+o\bigl(v^{\frac{d-4}{d-2}}\bigr)$
as $v\to\infty$, then $\delta\mu_{d-2}\le0$ and $\delta\mu_{d-4}\ge0$. The
universal term, which is of lower order, is not constrained.
\end{enumerate}
\end{cor}

\begin{proof}
(a) and the first part of (b) are Theorem~\ref{thm:concavity}. For the
limits in (b), concavity gives
$\phi(2\rho)-\phi(\rho)\le\rho\phi'(\rho)\le2[\phi(\rho)-\phi(\rho/2)]$ for
one-sided derivatives; by the assumptions both bounds tend to $0$ as
$\rho\to0$ and differ from $\mu'\rho$ by $o(1)$ as $\rho\to\infty$, which
gives the limits of $\cF_3=\rho\phi'-\phi$. In (c) and (d), concavity and
$\tilde\phi=o(v)$ at $0$ make $\tilde\phi(v)/v$ non-increasing with
supremum $0$, so the asymptotic slope $\delta\mu_{d-2}$ is $\le0$. A
concave function satisfies $2\tilde\phi(2v)\ge\tilde\phi(v)+\tilde\phi(3v)$.
In (c) the linear terms cancel and this gives
$-2\Delta a\log\frac43\ge-o(1)$, hence $\Delta a\le0$. In (d) it gives
$\delta\mu_{d-4}\,v^\alpha[2^{1+\alpha}-1-3^\alpha]\ge-o(v^\alpha)$ with
$\alpha=\frac{d-4}{d-2}\in(0,1)$, and the bracket is positive by concavity
of $x\mapsto x^\alpha$. Finally, $s_{\rm UV}$ satisfies
$\rho^2s_{\rm UV}''-\rho s_{\rm UV}'=8a_{\rm UV}$, which gives
\eqref{eq:a-of-rho}.
\end{proof}

\begin{rem}[Monotone in $d=3$, bounded in $d=4$]
\label{rem:d3d4}
In $d=3$, concavity is equivalent to the monotonicity of $\cF_3$, which
interpolates between $F_{\rm UV}$ and $F_{\rm IR}$. In $d=4$ it is
equivalent to the bound~\eqref{eq:a-of-rho}, which gives
$a_{\rm IR}\le a_{\rm UV}$ but not the monotonicity of $a(\rho)$. In the
notation of Liu and Mezei, $a(\rho)=\mathcal S_4(\rho)/4$, where
$\mathcal S_4=\frac12(\rho^2s''-\rho s')$ is their renormalised
entanglement entropy~\cite{LiuMezei:2012}; it does not depend on the
subtraction, because $\rho^2s_{\rm UV}''-\rho s_{\rm UV}'$ is constant.
Liu and Mezei found holographic flows in which $\mathcal S_4$ is neither
monotonic nor positive~\cite{LiuMezei:2012}. This is consistent with
Corollary~\ref{cor:dims}, which asserts only~\eqref{eq:a-of-rho}. In the
holographic flow of Section~\ref{subsec:holo}, $a(\rho)$ happens to be
monotonic. Part~(d) is the content of~\cite[Sec.~V]{Casini:2016ifg}; in
lattice form it says that, for $d\ge5$, the leading deviation of
$\tilde\phi$ from linearity is the curvature term $v^{(d-4)/(d-2)}$, not
the universal term.
\end{rem}

\subsection{Local functionals, fixed points and the Markov subtraction}
\label{subsec:local}

Which functionals satisfy (L1)--(L3)? Write $\tau=\log\lambda$, so that the
induced metric on the edge is $e^{2\tau}\hat g$ with $\hat g$ the round
metric of $S^{d-2}$ (Lemma~\ref{lem:cone}(a)).

\begin{prop}[Local functionals] \tagN
\label{prop:local-val}
\begin{enumerate}[label=\textup{(\alph*)}]
\item Every first-order local functional
$\int L(\Omega,\lambda,\nabla\lambda)\,d\Omega$, with $L$ continuous, is a
valuation on piecewise $C^1$ cuts.
\item Let $d\ge3$. A zeroth-order valuation $V_G$ takes the same value on
all boosted round cuts of each radius if and only if
$G(\lambda)=\alpha\lambda^{d-2}+\beta$.
\item In $d=4$, the functional
$W(\lambda)=\int_{S^2}\bigl[\tau+\tfrac12|\nabla\tau|^2\bigr]d\Omega$ takes the
same value on all boosted round cuts of each radius, while
$\int\tau\,d\Omega$ does not: on $\lambda_n$ with rapidity $\eta$,
$\int\tau=4\pi[\log\rho-(\eta\coth\eta-1)]$ and
$\frac12\int|\nabla\tau|^2=4\pi(\eta\coth\eta-1)$.
\item For $d\ge5$, the integrated scalar curvature of the edge,
$\int\sqrt h\,R[h]=\int e^{(d-4)\tau}\bigl[(d-2)(d-3)+(d-3)(d-4)|\nabla\tau|^2\bigr]d\Omega$,
takes the same value on all boosted round cuts of each radius.
\item The functionals in (c) and (d) are not continuous in the supremum
norm at round cuts: on the order statistics of
Lemma~\ref{lem:boosted}(c), $|\nabla\tau|^2$ does not tend to zero.
\end{enumerate}
\end{prop}

\begin{proof}
(a) For piecewise $C^1$ cuts $\lambda,\mu$, at almost every point the pairs
$(\lambda\vee\mu,\nabla(\lambda\vee\mu))$ and
$(\lambda\wedge\mu,\nabla(\lambda\wedge\mu))$ are a permutation of
$(\lambda,\nabla\lambda)$ and $(\mu,\nabla\mu)$. (b) Sufficiency is
Lemma~\ref{lem:boosted}(a). Conversely, since
$V_G(\lambda_n)=|S^{d-2}|\,\mathbb E_d[G(\rho h_\eta)]$, the hypothesis says
that $G(\rho)=\mathbb E_d[G(\rho h_\eta)]$ for all $\rho,\eta$. By
Theorem~\ref{thm:concavity} applied to $G$ and to $-G$, the function
$v\mapsto G(v^{1/(d-2)})$ is both concave and convex. (c) Direct
integration with $u$ uniform on $[-1,1]$: $\mathbb E_4[\log h_\eta]=1-\eta\coth\eta$,
and $|\nabla\tau|^2=\sinh^2\eta\,(1-u^2)h_\eta(u)^2$ integrates to
$2(\eta\coth\eta-1)$. (d) For $h=e^{2\tau}\hat g$ on an
$n$-dimensional manifold, $\sqrt hR[h]=e^{(n-2)\tau}\sqrt{\hat g}\,[\hat R-2(n-1)\hat\nabla^2\tau-(n-1)(n-2)|\hat\nabla\tau|^2]$;
integrating the Laplacian term by parts gives the stated form with
$n=d-2$. The edge of a boosted round cut is isometric to the round sphere.
(e) The order statistic $\lambda^{(k)}$ coincides piecewise with boosted
cuts $\lambda_{n_i}$, whose gradients are of order $\eta$ uniformly in $N$;
numerically, the mean of $|\nabla\tau^{(k)}|^2$ stays near $0.7$ for
$\eta=0.8$ as $N$ grows from $64$ to $1024$ (Appendix~\ref{app:checks}).
\end{proof}

\begin{rem}[Why $d=4$ needs the Markov subtraction]
\tagE~\cite{CTT:all,Casini:2016ifg}, in lattice form \tagN
\label{rem:markov-sub}
For a conformal field theory the entropies of regions with edges on $N^+$
are local functionals of the cut~\cite{CTT:all}. In $d=3$ they are
$\mu\int\lambda\,d\Omega/\epsilon-F$: a zeroth-order valuation plus a
constant, so (L1)--(L3) hold with $\hat\Phi=-F$, and
Theorem~\ref{thm:averaging} is saturated. In $d=4$ the logarithmic term is
the Wess--Zumino action $-\frac a\pi W(\lambda)$ of the dilaton $\tau$ on
$S^2$~\cite[Sec.~5]{CTT:all}; by Proposition~\ref{prop:local-val}(c) its
gradient term is what makes $-\frac a\pi\int\tau$ Lorentz invariant, and by
(e) it violates (L3). Accordingly, the full entropy of a four-dimensional
conformal field theory violates \eqref{eq:averaging}:
$s(\rho)-\mathbb E_4[s(\rho h_\eta)]=-4a(\eta\coth\eta-1)<0$. For $d\ge5$ the
curvature term (d) plays the same role. Subtracting the ultraviolet
fixed point keeps (L1), because its entropy is a valuation on the cone
(the Markov property~\cite{CTT:null,CTT:all}), keeps (L2), and is designed
to restore (L3), since the gradient terms are ultraviolet. This is the
mechanism of Casini, Test\'e and Torroba~\cite{Casini:2016ifg}; in $d=3$ no
subtraction is needed because the ultraviolet functional is of zeroth
order.
\end{rem}

\subsection{Removing the crossings}
\label{subsec:nocorners}

Boosted round cuts cross along $(d-3)$-spheres
(Proposition~\ref{prop:cross}), and a sorting network applied to them
produces cuts with corners, the null corners of~\cite{CHMY:2015}. The
following theorem shows that an arbitrarily small perturbation of the
inputs removes all crossings from the argument.

For $c\in\R$, $w>0$ and $t\in[0,1]$ let $\kappa_{c,w,t}:\R\to\R$ be the
non-decreasing map that is the identity outside $(c-w,c+w)$, constant equal
to $c$ on $[c-\frac{tw}2,c+\frac{tw}2]$, and linear in between. It depends
continuously on $(c,w,t,x)$ and $|\kappa_{c,w,t}-\mathrm{id}|\le w$; smooth
versions with the same properties exist.

\begin{thm}[No crossings] \tagN
\label{thm:nocorners}
Let $\lambda_1,\dots,\lambda_N\in\mathcal C$, and let $\delta>0$ be smaller
than $\min_{i,\Omega}\lambda_i(\Omega)$. There is a
family $(Q_\Omega)_{\Omega\in S^{d-2}}$ of non-decreasing maps
$Q_\Omega:\R\to\R$, continuous in $\Omega$, with $|Q_\Omega-\mathrm{id}|<\delta$,
such that the cuts $\tilde\lambda_i(\Omega)=Q_\Omega(\lambda_i(\Omega))$
have the following properties.
\begin{enumerate}[label=\textup{(\alph*)}]
\item Every two cuts obtained from $\tilde\lambda_1,\dots,\tilde\lambda_N$
by finitely many operations $\vee,\wedge$ are band-separated. In particular,
every comparator of every sorting network applied to
$\tilde\lambda_1,\dots,\tilde\lambda_N$ acts on a band-separated pair.
\item The outputs are the order statistics $\tilde\lambda^{(k)}=Q\circ\lambda^{(k)}$,
and $\|\tilde\lambda^{(k)}-\lambda^{(k)}\|_\infty<\delta$.
\item If the $\lambda_i$ are smooth and smooth maps $\kappa$ are used, every
cut produced by the network is smooth.
\end{enumerate}
\end{thm}

\begin{proof}
\emph{Construction.} Enumerate the pairs $p=(i_p,j_p)$, $1\le p\le P$, put
$w=\delta/(2P)$, and let $\chi:[0,\infty)\to[0,1]$ be continuous, equal to
$1$ on $[0,\frac w8]$ and to $0$ on $[\frac w4,\infty)$. Set
$Q^0_\Omega=\mathrm{id}$ and
$Q^p_\Omega=\kappa_{c_p(\Omega),w,t_p(\Omega)}\circ Q^{p-1}_\Omega$, with
$c_p(\Omega)=Q^{p-1}_\Omega(\lambda_{i_p}(\Omega))$ and
$t_p(\Omega)=\chi\bigl(|Q^{p-1}_\Omega(\lambda_{i_p}(\Omega))-Q^{p-1}_\Omega(\lambda_{j_p}(\Omega))|\bigr)$,
and let $Q_\Omega=Q^P_\Omega$. Each step is non-decreasing and moves points
by at most $w$, and everything is continuous in $\Omega$. On the open set
where the two values differ by less than $\frac w8$ after step $p-1$, which
contains $\{\lambda_{i_p}=\lambda_{j_p}\}$, step $p$ maps both into the flat
part, so they are equal after step $p$ and hence after all later steps.
Thus $\tilde\lambda_i=\tilde\lambda_j$ on a neighbourhood of
$\{\lambda_i=\lambda_j\}$ for every $i,j$.

\emph{Band separation of the inputs.} Let $\Omega_0$ be any point. If
$\lambda_i(\Omega_0)\ne\lambda_j(\Omega_0)$, say $\lambda_i>\lambda_j$ near
$\Omega_0$, then $\tilde\lambda_i\ge\tilde\lambda_j$ near $\Omega_0$ because
$Q_\Omega$ is non-decreasing. If $\lambda_i(\Omega_0)=\lambda_j(\Omega_0)$, then
$\tilde\lambda_i=\tilde\lambda_j$ near $\Omega_0$. So every pair of inputs is
ordered on a neighbourhood of every point.

\emph{Band separation of all lattice combinations.} Fix $\Omega_0$ and a
neighbourhood $U$ on which every pair of inputs is ordered. The relation
``$\tilde\lambda_a\le\tilde\lambda_b$ on $U$'' is a total preorder on the
indices; choose a permutation $\sigma$ with
$\tilde\lambda_{\sigma(1)}\le\dots\le\tilde\lambda_{\sigma(N)}$ on $U$. A
lattice polynomial in $N$ variables, evaluated on a strictly increasing
tuple $x_{\sigma(1)}<\dots<x_{\sigma(N)}$, returns the coordinate in a fixed
position; by continuity it does so on weakly increasing tuples. Hence two
lattice polynomials in the $\tilde\lambda_i$ are, on $U$, two of the
$\tilde\lambda_{\sigma(m)}$, which are ordered on $U$. This proves (a).

(b) $Q_\Omega$ is non-decreasing, so it commutes with pointwise order
statistics, and order statistics are $1$-Lipschitz in the supremum norm.
(c) By the previous step every cut produced by the network coincides near
each point with one of the smooth $\tilde\lambda_i$.
\end{proof}

\begin{cor}[Band-submodularity suffices] \tagN
\label{cor:band}
Theorem~\ref{thm:averaging}, and hence Theorem~\ref{thm:concavity} and
Corollary~\ref{cor:dims}, hold for band-submodular $\Phi$ satisfying
\textup{(L2)} and \textup{(L3)}. In the resulting proof of the entropic
$c$-, $F$- and $a$-theorems, strong subadditivity is applied only to pairs
of smooth cuts that coincide near the set where they cross over, and no
region with a null corner occurs.
\end{cor}

\begin{proof}
Apply Lemma~\ref{lem:sorting} to $\tilde\lambda_i=Q_\Omega\circ\lambda_{n_i}$,
with $\delta=\delta_N\to0$ and smooth $\kappa$. The comparators are
band-separated by Theorem~\ref{thm:nocorners}. In the proof of
Theorem~\ref{thm:averaging}, $\hat\Phi(\tilde\lambda_i)-\hat\Phi(\lambda_{n_i})\to0$
uniformly in $i$ by (L3), the order statistics satisfy
$\|\tilde\lambda^{(k)}-\rho_k\|_\infty\le\delta_N+\|\lambda^{(k)}-\rho_k\|_\infty\to0$,
and the $V_G$-terms change by $o(1)$ because $G$ is uniformly continuous on
compact sets. The rest of the proof is unchanged.
\end{proof}

\begin{rem}[Relation to the assumptions of Casini, Huerta, Myers and Yale]
\label{rem:CHMY-ab}
CHMY~\cite[Sec.~4]{CHMY:2015} assume a Lorentz-invariant regularisation
for regions with null corners that satisfies strong subadditivity
(their assumptions (a) and (b)), and that wiggly spheres can be replaced by
round ones (assumption (c)). Corollary~\ref{cor:band} shows that (a) and
(b) are needed only for pairs of regions without corners that coincide
near their crossover, while (c) is (L3). Casini, Test\'e and Torroba
observe that cusp contributions cancel in the strong-subadditivity
combination and propose to smooth cusps by small
deformations~\cite[Secs.~4.3, 5.1]{CTT:all}. Theorem~\ref{thm:nocorners}
gives a global form of this idea at the level of the inputs: one
monotone perturbation, fixed before the network is applied, removes every
crossing that the network would produce. It is essential that the
perturbation depends on $\Omega$: for $d\ge4$, the common value of two
boosted cuts varies along their crossing sphere, and a single map $Q$
independent of $\Omega$ leaves crossings (Appendix~\ref{app:checks}).
\end{rem}

Open problem~\ref{prob:corner} asked when the sector inequality survives
the limit in which the band between the sectors closes. By
Corollary~\ref{cor:band} that limit is not needed for the entropic
theorems: what is needed is the sector inequality itself, for pairs that
agree on a band, together with (L2) and (L3). The next section states this
in terms of the sector fluxes.
\section{From sector fluxes to the entropic theorems}
\label{sec:fluxes}

Section~\ref{sec:lattice} reduces the entropic theorems to three
properties of a functional on cone cuts. Here we relate them to the
rigorous objects of Section~\ref{sec:sectors}. The comparator inequality
for a band-separated pair is exactly the sector inequality of
Proposition~\ref{prop:sector-flux}(b); what is missing is a functional
whose second differences are the sector fluxes, and its continuity at
round cuts.

\subsection{The comparator defect is a difference of sector fluxes}
\label{subsec:defect}

Let $f,g\in\mathcal C$ be band-separated. Choose an open set $\Omega_R$
with smooth boundary such that $\overline{\{f<g\}}\subset\Omega_R$ and
$\partial\Omega_R$ lies in the interior of $\{f=g\}$, and put
$\Omega_L=S^{d-2}\setminus\overline{\Omega_R}$ and
$K=\partial\Omega_R$. (Such $\Omega_R$ exist: the closures of $\{f>g\}$
and $\{f<g\}$ are disjoint, and a smooth function separating them has a
regular level set between them.) Then $\Omega_L\supset\{f>g\}$, the sets
$\Omega_L,\Omega_R$ are disjoint and open, and
$K\subset\overline{\Omega_L}\cap\overline{\Omega_R}$. With the notation of
Section~\ref{sec:sectors}, take the sectors $\Omega_1=\Omega_L$,
$\Omega_2=\Omega_R$ and the cuts
\[
x=g|_{\Omega_L}\le x'=f|_{\Omega_L},\qquad y=f|_{\Omega_R}\le y'=g|_{\Omega_R} .
\]
Off $K$, $f=(x',y)$, $g=(x,y')$, $f\vee g=(x',y')$ and $f\wedge g=(x,y)$.

\begin{prop}[Comparators and sector fluxes] \tagN
\label{prop:comparator}
Assume Hypotheses~\ref{hyp:net} and~\ref{hyp:split}.
\begin{enumerate}[label=\textup{(\alph*)}]
\item $\cD(x,x';y')\le\cD(x,x';y)$.
\item The regions $L_x,L_{x'},R_y,R_{y'}$ do not depend on how the cuts are
specified over $K$: they are unchanged if the full generators over $K$
are replaced by the segments below the common value $f=g$.
\item Formally, with $S^K(h)$ the entropy of the diamond whose cut is $h$
off $K$ and $+\infty$ over $K$,
\[
\cD(x,x';y)-\cD(x,x';y')=S^K(f)+S^K(g)-S^K(f\vee g)-S^K(f\wedge g).
\]
\end{enumerate}
\end{prop}

\begin{proof}
(a) is Proposition~\ref{prop:sector-flux}(b). (b) By the proof of
Lemma~\ref{lem:sector}(b), a point $p$ spacelike to the origin lies in
$L_x$ exactly when $\mathrm{cap}^+(p)\subset\Omega_L$ and the segments over
$\Omega_L$ below $x$ miss $J^+(p)$. If the generators over $K$ are cut at a
finite height, the first condition becomes
$\mathrm{cap}^+(p)\cap\Omega_R=\emptyset$, together with a condition on the
segments over $K$. Since $\mathrm{cap}^+(p)$ is open and
$K\subset\overline{\Omega_R}$, a cap that meets $K$ meets $\Omega_R$; so the
two descriptions agree. The same argument with
$K\subset\overline{\Omega_L}$ applies to $R_y$. (c) is the formal meaning of
$\cD$ in Section~\ref{sec:sectors}, applied to the cuts listed above.
\end{proof}

So the comparator inequality for a band-separated pair holds rigorously
for the ``spiked'' entropies $S^K$, whose cuts run to infinity along the
generators over the measure-zero set $K$, and the spikes are invisible to
the algebras that define $\cD$. Near $K$ the four cuts
$f,g,f\vee g,f\wedge g$ coincide; if the contribution of a spike depends
only on the cut near it, the spikes cancel in (c) and the right-hand side
is the comparator defect of the entropy itself. At a conformal fixed point
on $N^+$ the entropies are local functionals of the
cut~\cite{CTT:all}, and cusps along null generators do not contribute to
the strong-subadditivity combination~\cite[Sec.~4.3]{CTT:all}. We record
the needed property as a hypothesis on the rigorous quantities.

\begin{defn}
\label{def:potential}
A \emph{potential} for the sector fluxes is a Lorentz-invariant
$\Phi:\mathcal C_\infty\to\R$ on smooth cuts such that
\[
\Phi(f)+\Phi(g)-\Phi(f\vee g)-\Phi(f\wedge g)=\cD(x,x';y)-\cD(x,x';y')
\]
for every band-separated pair $(f,g)$ and every choice of $\Omega_R$ as
above, all fluxes being finite.
\end{defn}

\begin{hyp}[Integrability of the sector fluxes]
\label{hyp:potential}
The sector fluxes admit a potential.
\end{hyp}

\begin{hyp}[Continuity]
\label{hyp:continuity}
Some potential satisfies \textup{(L3)}.
\end{hyp}

Hypothesis~\ref{hyp:potential} contains a consistency condition that can
be tested on the rigorous quantities alone: the right-hand side of
Definition~\ref{def:potential} must not depend on the choice of $\Omega_R$.
Two potentials differ by a Lorentz-invariant functional that is additive
on band-separated pairs; every local functional of the cut, of any order,
has this property, because near each point $f\vee g$ and $f\wedge g$
coincide with $f$ or $g$.

\begin{thm}[The entropic theorems from the sector fluxes]
\tagN, conditional on Hypotheses~\ref{hyp:potential} and~\ref{hyp:continuity}
\label{thm:flux-entropic}
Assume Hypotheses~\ref{hyp:net}, \ref{hyp:split}, \ref{hyp:potential}
and~\ref{hyp:continuity}, and let $\Phi$ be a potential satisfying
\textup{(L3)}.
\begin{enumerate}[label=\textup{(\alph*)}]
\item $\Phi$ is band-submodular, and the conclusions of
Theorems~\ref{thm:averaging}, \ref{thm:concavity} and
Corollary~\ref{cor:dims} hold for $\phi(\rho)=\Phi(\rho)$.
\item If $\Phi'$ is another potential satisfying \textup{(L3)}, then
$\Phi'(\rho)-\Phi(\rho)=\alpha\rho^{d-2}+\beta$. Consequently the
differences $\cF_d(\rho_1)-\cF_d(\rho_2)$, and in $d=4$ the function
$a(\rho)-a_{\rm UV}$ of~\eqref{eq:a-of-rho}, are determined by the sector
fluxes.
\end{enumerate}
\end{thm}

\begin{proof}
(a) By Proposition~\ref{prop:comparator}(a) the comparator defect of
$\Phi$ is non-negative on band-separated pairs; Lorentz invariance is part
of Definition~\ref{def:potential}; apply Corollary~\ref{cor:band}. (b) The
difference $W=\Phi'-\Phi$ is Lorentz invariant, additive on band-separated
pairs and satisfies (L3). Corollary~\ref{cor:band} applies to $W$ and to
$-W$, so $w(\rho)=W(\rho)$ satisfies~\eqref{eq:averaging} with equality, and
by Theorem~\ref{thm:concavity} $v\mapsto w(v^{1/(d-2)})$ is affine. Adding
$\alpha v+\beta$ to $\tilde\phi$ changes $\cF_d$ by the constant $-\beta$ and
leaves $\tilde\phi''$ unchanged.
\end{proof}

\subsection{Where the hypotheses hold}
\label{subsec:where}

\paragraph{Conformal fixed points.} The vacuum of a conformal field theory
is Markovian on $N^+$~\cite{CTT:null,CTT:all}: its entropies are
valuations on the cone, and formally $\cD\equiv0$. Then
Hypotheses~\ref{hyp:potential} and~\ref{hyp:continuity} hold with
$\Phi\equiv0$, and the lattice argument carries no information. This is
as it should be: by Theorem~\ref{thm:flux-entropic}(b) the sector fluxes
determine only differences of $\cF_d$, and at a fixed point the value of
$F$ or $a$ is a normalisation (Section~\ref{sec:whichF}). In $d=2$ the same
holds: $s(\rho)=\frac c3\log\rho+{\rm const}$ is a valuation on $S^0$, and the
flux between ultraviolet and infrared regions encodes $c_{\rm UV}-c_{\rm IR}$.

\paragraph{Holographic theories.} For theories with an Einstein gravity
dual, the HRT area functional of regions with edges on $N^+$, renormalised
by its local counterterms, is a candidate potential. It is Lorentz
invariant, and it satisfies strong subadditivity, also for crossing cuts,
by the maximin construction~\cite{Wall:2012uf} applied to the achronal
surface $N^+$ as a limit of boundary Cauchy surfaces; for regions on a
common time slice this is the theorem of Headrick and
Takayanagi~\cite{HeadrickTakayanagi:2007}. CTT construct these surfaces at fixed points and show that they
reproduce the Markov property~\cite[Sec.~4]{CTT:all}; in $d=4$ they verify
to second order in the deformation that wiggly cuts approach round ones
after the subtraction of Remark~\ref{rem:markov-sub}~\cite[App.~C]{CTT:all}.
So in holography (L1), (L2) and, perturbatively, (L3) hold.
Section~\ref{subsec:holo} tests the conclusion of
Theorem~\ref{thm:flux-entropic} in holographic flows at finite coupling
of the deformation.

\paragraph{Free fields.} For free fields the sector fluxes are defined
and Lorentz covariant (Proposition~\ref{prop:sector-flux}), but we know of
no construction of a potential. A natural candidate is the limit of the
mutual-information regularisation of~\cite{CHMY:2015} on cuts, which
requires regulating regions off the cone; with both edges on $N^+$ the
regulating regions are null separated and their mutual information is
infinite.

\subsection{What remains of the corner problem}
\label{subsec:corner-remains}

Open problem~\ref{prob:corner} asked for hypotheses under which the
sector inequality survives the closing of the band between the sectors.
Corollary~\ref{cor:band} shows that the entropic theorems do not need this
limit. The step that separates the rigorous core of
Sections~\ref{sec:cuts} and~\ref{sec:sectors} from rigorous entropic $F$-
and $a$-theorems is now the following.

\begin{prob}[Potential and continuity] \tagC
\label{prob:potential}
Prove Hypotheses~\ref{hyp:potential} and~\ref{hyp:continuity} for a class
of interacting theories, or for free fields with the subtraction of
Remark~\ref{rem:markov-sub} in $d\ge4$. By Theorem~\ref{thm:flux-entropic}
and Corollary~\ref{cor:dims}, this gives the entropic $F$-theorem in $d=3$
and the inequality~\eqref{eq:a-of-rho}, hence $a_{\rm IR}\le a_{\rm UV}$,
in $d=4$.
\end{prob}

The difference from Open problem~\ref{prob:corner} is that no
statement about regions with corners, and no limit in which sectors touch,
is involved: the comparators of Corollary~\ref{cor:band} act on smooth cuts
that coincide on a band, which is exactly the setting of
Proposition~\ref{prop:sector-flux}.
\section{Which \texorpdfstring{$F$}{F}, and the finite split energy}
\label{sec:whichF}

\subsection{The entropic theorems compare one regularisation at two ends}
\label{subsec:normalisation}

By Theorem~\ref{thm:flux-entropic}(b), the sector fluxes of a flow
determine $\cF_d$ up to an additive constant, and at a fixed point they
vanish. An entropic $F$-theorem therefore has two separate ingredients:
the inequality $\cF_3(\rho_1)\ge\cF_3(\rho_2)$ for $\rho_1<\rho_2$, which
is a property of the fluxes, and the identification of the end values
$\cF_3(0^+)$ and $\cF_3(\infty)$ with fixed-point data, which depends on
how the potential is normalised. Different regularisations give different
fixed-point values, and the theorem compares one regularisation at both
ends. For $d=3$ three normalisations are in use:
\begin{itemize}
\item $\sF$, the constant term of the shell mutual information of
Section~\ref{sec:fixed}, an invariant of the local net;
\item $F_{\rm ent}$, minus the constant term of the regularised entanglement
entropy of a disk;
\item $F_{S^3}=-\log|Z_{S^3}|$.
\end{itemize}
For conformal field theories $F_{\rm ent}=F_{S^3}$~\cite{Casini:2011cmp},
and for theories without superselection or topological sectors $\sF$ is
expected to agree with them~\cite{CHMY:2015}; for the free scalar,
Section~\ref{subsec:scalar} gives numerical support for $\sF=F_{S^3}$.
They differ in two situations.

\paragraph{Orbifolds.} By Corollary~\ref{cor:F-index}(c) and
Remark~\ref{rem:whichF}, $\sF(\cA^G)=\sF(\cA)+\frac12\log|G|$ while
$F_{S^3}(T/G)=F_{S^3}(T)+\log|G|$.

\paragraph{Topological sectors.} A topological quantum field theory with
total quantum dimension $\mathcal D$ has $F_{S^3}=-\log S_{00}=\log\mathcal D$~\cite{Witten:1989},
equal to its topological entanglement entropy
$\gamma$~\cite{KitaevPreskill:2006,LevinWen:2006}. Its entanglement entropies
have the form $S(X)=\alpha|\partial X|-\gamma\,b_0(\partial X)$, with $b_0$ the
number of boundary components. For a disk $A$ and the exterior $B$ of a
concentric disk, $\partial A$ and $\partial B$ are circles and
$\partial(A\cup B)$ has two components, so
\[
I(A:B)=(\alpha|\partial A|-\gamma)+(\alpha|\partial B|-\gamma)-(\alpha|\partial A|+\alpha|\partial B|-2\gamma)=0 .
\]
The shell mutual information does not see $\gamma$: for a product of a
conformal field theory $T$ with such a theory,
$F_{S^3}(T\otimes{\rm TQFT})=F_{S^3}(T)+\log\mathcal D$, while the shell
mutual information is that of $T$.

\begin{table}[!ht]
\centering\small
\renewcommand{\arraystretch}{1.2}
\begin{tabular}{@{}lcc@{}}
\toprule
theory & $F_{S^3}$ & shell constant $\sF$\\
\midrule
conformal scalar & $\frac{\log2}8-\frac{3\zeta(3)}{16\pi^2}=0.06381$ & $0.0633\pm0.0006$ (numerical, Sec.~\ref{subsec:scalar})\\
orbifold $T/G$ & $F_{S^3}(T)+\log|G|$ & $\sF(T)+\frac12\log|G|$ (Cor.~\ref{cor:F-index})\\
$T\otimes{}$TQFT & $F_{S^3}(T)+\log\mathcal D$ & $\sF(T)$\\
\bottomrule
\end{tabular}
\caption{Two normalisations of $F$ in $d=3$. $\mathcal D$ is the total
quantum dimension of the topological theory.}
\label{tab:whichF}
\end{table}

\begin{prop}[Orbifold flows] \tagN, conditional on the touching limit at every scale
\label{prop:orbifold-flow}
Let $\cA$ be a net with a renormalisation group flow, and $G$ a finite
group of internal symmetries, unitarily implemented, commuting with the
Poincar\'e group and fixing $\Omega$. Let $s_\epsilon(R)=\frac12I(B_{R-\epsilon/2}:B_{R+\epsilon/2}')$
be the mutual-information regularised entropy of~\cite{CHMY:2015}, and
assume that for every $R$
\[
\lim_{\epsilon\to0}\bigl[I_\cA(B_{R-\epsilon/2}:B_{R+\epsilon/2}')-I_{\cA^G}(B_{R-\epsilon/2}:B_{R+\epsilon/2}')\bigr]=\log|G| ,
\]
the touching limit of Casini, Huerta, Mag\'an and Pontello~\cite{CHMP:SS}.
Then $s^{\cA^G}_\epsilon-s^\cA_\epsilon\to-\frac12\log|G|$ pointwise. In
particular $s^{\cA^G}_\epsilon$ satisfies the averaging
inequality~\eqref{eq:averaging} in the limit if and only if
$s^\cA_\epsilon$ does, and the two $F$-functions differ by the constant
$\frac12\log|G|$ at every scale.
\end{prop}

\begin{proof}
The first statement is the assumption divided by $2$. The averaging
inequality is invariant under adding a constant, because $\mathbb E_d$ is a
probability measure, and $\cF_d$ shifts by minus the constant.
\end{proof}

So the entropic $F$-theorem for an orbifold flow is equivalent to that of
the parent flow. Its two ends are both shifted by $\frac12\log|G|$ in the
mutual-information normalisation, and by $\log|G|$ in the
$F_{S^3}$-normalisation; the difference $F_{\rm UV}-F_{\rm IR}$ is the
same. The bounds $0\le I_\cA-I_{\cA^G}\le2\log|G|$ hold for any regions by
Proposition~\ref{prop:index}; the value $\log|G|$ in the touching limit
uses intertwiners localised near the touching surface, which is an
ultraviolet statement and is expected to hold at every $R$.

\begin{rem}[Flows to topological phases]
\label{rem:topflow}
For a flow from a conformal field theory to a gapped phase with
topological entanglement entropy $\gamma$, the $F$-function of the
entanglement entropy tends to $\gamma$ in the infrared, and the entropic
$F$-theorem gives $F_{\rm UV}\ge\gamma$, the bound used by
Grover~\cite{Grover:2014}. The shell mutual information of the infrared
fixed point vanishes, so in the $\sF$-normalisation of the fixed points the
infrared value is $0$. For the mutual-information regularised $F$-function
along the flow, the infrared limit depends on whether $\epsilon\to0$ is
taken before or after $R$ exceeds the correlation length, that is, on
whether the annulus between the two disks is thin or thick on the scale
of the gap. We do not settle this. The statement that holds in every
normalisation is the difference form of
Theorem~\ref{thm:flux-entropic}(b).
\end{rem}

\begin{rem}[Which $a$]
In $d=4$ the same structure holds with $a(\rho)-a_{\rm UV}$ in place of
$\cF_3$. The entropic coefficient $\sS$ of a free Maxwell field differs
from the anomaly (Remark~\ref{rem:maxwell}); by Corollary~\ref{cor:F-index}(a)
finite-index extensions do not change $\sS$, and by
Theorem~\ref{thm:flux-entropic}(b) the lattice argument compares
$a(\rho)$ with the subtracted ultraviolet value in one regularisation.
An entropic $a$-theorem for gauge fields therefore concerns the entropic
coefficients, as in Remark~\ref{rem:maxwell}.
\end{rem}

\subsection{The finite split energy}
\label{subsec:split-energy}

Conjecture~\ref{conj:split-energy-d} would make Theorem~\ref{thm:cut-qnec}
unconditional. Two remarks reduce it to a small class of theories.

\begin{prop}[Stability of Hypothesis~\ref{hyp:energy}] \tagN, elementary
\label{prop:energy-stable}
If the nets $\cA$ on $\cH_\cA$ and $\cC$ on $\cH_\cC$ satisfy
Hypothesis~\ref{hyp:energy}, so does $\cA\otimes\cC$ on
$\cH_\cA\otimes\cH_\cC$.
\end{prop}

\begin{proof}
Let $\Phi_\cA$, $\Phi_\cC$ be the vectors of Hypothesis~\ref{hyp:energy}
for a probe $Y$. After reordering the tensor factors,
$\Phi_\cA\otimes\Phi_\cC$ induces $x\otimes y\mapsto\omega(xy)$ on the
algebraic tensor product of $(\cA\otimes\cC)(L_0)$ and $(\cA\otimes\cC)(Y)$,
hence on its weak closure by normality, and the null translation generator
of $\cA\otimes\cC$ is $P_u^\cA\otimes\mathbf1+\mathbf1\otimes P_u^\cC$, whose
expectation is the sum of two finite numbers.
\end{proof}

The same holds for the canonical split states of
Conjecture~\ref{conj:split-energy-d}: the construction of Doplicher and
Longo~\cite{Doplicher:1984} uses the modular conjugation of a product
vector, which factorises, so the canonical type I factor of a tensor
product is the tensor product of the canonical factors.
For orbifolds $\cA^G$ the natural candidate is the restriction of the
split state of $\cA$; whether its vacuum-sector component still has
finite energy requires an argument we do not have. So the first case is
the free field, as in $d=2$. For free fields the split property is
known~\cite{Buchholz:1974,DAntoniLongo:1983}. The modular objects of
second-quantisation nets are second quantised, so one expects the
canonical split state to be quasi-free, with an averaged null energy
given by one-particle data. What has to be shown is that this energy is
finite when the gap between $\cA(Y)$ and $\cA(\hat D)'$ is finite. The energy is concentrated
near the boundary of the bounded region $\hat D$, so the infinite
transverse extent of the null plane, which obstructs the flux supremum
(Remark~\ref{rem:strip}), plays no role; the question is purely
ultraviolet, and it is the same in every dimension.
\FloatBarrier
\section{Tests: holographic flows and the free scalar}
\label{sec:tests}

\subsection{Holographic renormalisation group flows}
\label{subsec:holo}

We test the conclusions of Corollary~\ref{cor:dims} on round spheres in
domain-wall geometries
\[
ds^2=dr^2+e^{2A(r)}\bigl(-dt^2+d\rho^2+\rho^2d\Omega_{d-2}^2\bigr),\qquad
A'(r)=\frac1{L_{\rm UV}}+\Bigl(\frac1{L_{\rm IR}}-\frac1{L_{\rm UV}}\Bigr)\frac{1-\tanh(r/w)}2 ,
\]
with $L_{\rm UV}=1$, $L_{\rm IR}=\frac12$, $w=\frac12$ and $4G_N=1$. The null
energy condition is $A''\le0$, which holds. The geometry interpolates
between anti-de Sitter space of radius $L_{\rm UV}$ as $r\to+\infty$ and of
radius $L_{\rm IR}$ as $r\to-\infty$, so
$F_{\rm UV}/F_{\rm IR}=(L_{\rm UV}/L_{\rm IR})^2=4$ in $d=3$ and
$a_{\rm UV}/a_{\rm IR}=8$ in $d=4$, with $F=2\pi L^2$ and $a=\frac\pi2L^3$
in these units. For each radius $R$ the Ryu--Takayanagi
surface~\cite{RyuTakayanagi:2006} of the ball is found by shooting from its
tip, and its area is renormalised by subtracting the local ultraviolet
counterterm, $|S^1|\rho e^{A}$ in $d=3$ and
$|S^2|(\frac12\rho^2e^{2A}-\frac12A)$ in $d=4$, evaluated at the cutoff;
the integrand is written so that no large cancellations occur. In pure
anti-de Sitter space this reproduces $F=2\pi L^2$ to $10^{-6}$ and the
logarithmic coefficient $-4a=-2\pi L^3$ to $10^{-6}$. The script
\texttt{p2\_holo.py} carries out the computation.

\begin{figure}[t]
\centering
\includegraphics[width=\textwidth]{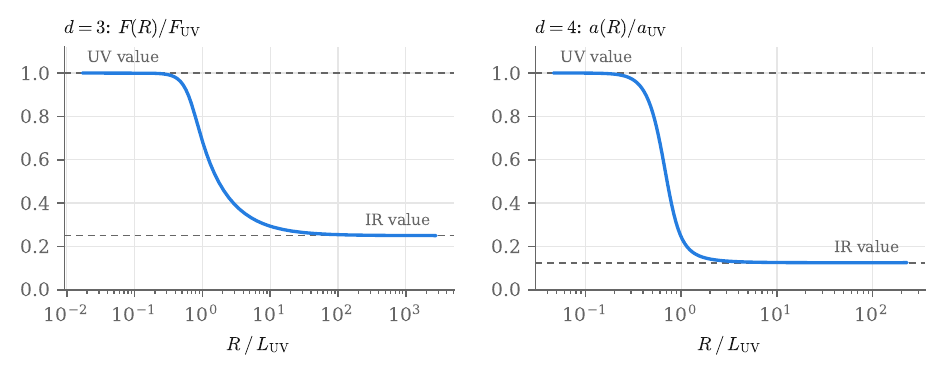}
\caption{Holographic domain-wall flows with $L_{\rm IR}/L_{\rm UV}=\frac12$.
Left: the entropic $F$-function $\cF_3(R)=Rs'-s$ in $d=3$, normalised by
$F_{\rm UV}$; it decreases from $1$ to $F_{\rm IR}/F_{\rm UV}=\frac14$.
Right: $a(R)=(R^2s''-Rs')/8$ in $d=4$, normalised by $a_{\rm UV}$; it stays
below $1$, as Corollary~\ref{cor:dims}(c) requires, and tends to
$a_{\rm IR}/a_{\rm UV}=\frac18$. Dashed lines mark the fixed-point
values.}
\label{fig:holo}
\end{figure}

\paragraph{$d=3$.} The renormalised entropy $s(R)$ is concave on the whole
range $0.017\le R\le2800$ (in units of $L_{\rm UV}$): the largest value of
$Rs''$ on the grid is $-3.5\times10^{-7}$, at the ultraviolet end. The
$F$-function $\cF_3=Rs'-s$ decreases monotonically from
$F_{\rm UV}=2\pi$ to $F_{\rm IR}=\pi/2$:
$\cF_3/F_{\rm UV}=0.99999$, $0.687$, $0.294$, $0.2544$ and $0.2502$ at
$R=0.05$, $1$, $10$, $100$ and $2500$ (Figure~\ref{fig:holo}). The averaging
inequality~\eqref{eq:averaging} holds at finite rapidity, with defects
between $4\times10^{-3}$ and $0.57$ for $\rho\in\{0.3,1,3\}$ and
$\eta\in\{0.3,1\}$.

\paragraph{$d=4$.} With $\Delta s=s-s_{\rm UV}$, $\Delta s$ is concave in
$v=R^2$ on $0.05\le R\le230$: $v^2\partial_v^2\Delta s\le-7\times10^{-5}$ on the
grid. The function~\eqref{eq:a-of-rho} satisfies $a(R)\le a_{\rm UV}$ and
tends to $a_{\rm IR}$: $a/a_{\rm UV}=0.99997$, $0.245$, $0.1260$ and $0.12508$
at $R=0.05$, $1$, $10$ and $100$, against $a_{\rm IR}/a_{\rm UV}=0.125$. In
this flow $a(R)$ is also monotonic, which the lattice argument does not
require (Remark~\ref{rem:d3d4}). The averaging inequality holds for
$\Delta s$ at finite rapidity (defects between $0.03$ and $1.1$ for
$\rho\in\{0.5,1.5,4\}$ and $\eta\in\{0.3,0.8\}$), while for the full ultraviolet entropy it
fails by $s_{\rm UV}(\rho)-\mathbb E_4[s_{\rm UV}(\rho h_\eta)]=-4a_{\rm UV}(\eta\coth\eta-1)$,
reproduced numerically to $10^{-6}$; this is the violation that the Markov
subtraction removes (Remark~\ref{rem:markov-sub}).

These computations test the conclusion of Theorem~\ref{thm:flux-entropic}
on round spheres. They do not test the hypotheses on wiggly cuts, which
in holography rest on the maximin construction and on the perturbative
computation of~\cite[App.~C]{CTT:all} (Section~\ref{subsec:where}).

\subsection{The free scalar in \texorpdfstring{$d=3$}{d=3}: a numerical base case}
\label{subsec:scalar}

No rigorous computation of $\sF$ is known in $d\ge3$ (Section~\ref{sec:fixed}).
We give a numerical determination for the free massless scalar, by the
method of Casini, Huerta, Myers and Yale~\cite{CHMY:2015}, on the radial
lattice of Srednicki~\cite{Srednicki:1993}. The field is expanded in angular
modes $e^{im\theta}$; each mode is a chain with sites $j=1,\dots,N$ at radius
$j$ (in lattice units) and Hamiltonian
$\frac12\sum_j\bigl[\pi_j^2+(j+\frac12)(\varphi_{j+1}/\sqrt{j+1}-\varphi_j/\sqrt j)^2+m^2\varphi_j^2/j^2\bigr]$.
The disk of sites $1,\dots,n$ has radius $n+\frac12$. For
$n_2=n_1+g$, the shell has width $\epsilon=g$ and mean radius
$R=\frac{n_1+n_2+1}2$, and since the global state of each mode is pure,
\[
I(R,\epsilon)=\sum_{m\in\Z}\Bigl[S_m(1..n_1)+S_m(1..n_2)-S_m(n_1+1..n_2)\Bigr].
\]
The Gaussian entropies are computed from the blocks of
$X=\frac12K^{-1/2}$ and $P=\frac12K^{1/2}$, obtained by diagonalising the
tridiagonal $K$ or, for large $N$, from the resolvent integral
$K^{-1/2}=\frac2\pi\int_0^\infty(K+t^2)^{-1}dt$, evaluated by the trapezoidal
rule in $\log t$ (agreement $5\times10^{-12}$). The $m=0$ mode converges like
$1/N$ in the box size and is extrapolated from $N=16000$, $32000$ and
$64000$ (spread $1.5\times10^{-6}$); $m=1,2,3$ converge like $1/N^2$. The
mode sum is carried until the terms are below $5\times10^{-12}$ (up to
$m=5851$); the terms decay exponentially in $m\epsilon/R$, and the last
$200$ modes contribute at most $3\times10^{-9}$.

We use gaps $g=2$ and $g=4$ and $28$ radii $21.5\le R\le291.5$ for each.
At fixed $g$ the data are fitted by
$I=\alpha R+\beta+\sum_jc_jR^{-j}+c'R^{-1}\log R+\dots$, and
$\sF=-\beta/2$. The coefficient of the leading term is
$\alpha g=0.2496$ for both gaps, that is $\alpha g/2\pi=0.0397$, the known
coefficient of the strip entropy of the free scalar~\cite{CasiniHuerta:2009rev}.
Including a term $R^{-1}\log R$ lowers the residuals by an order of
magnitude; fits with pure powers give systematically lower values of
$\sF$. Table~\ref{tab:scalar} lists representative fits.

\begin{table}[!ht]
\centering\small
\renewcommand{\arraystretch}{1.2}
\begin{tabular}{@{}lcccc@{}}
\toprule
fit & $g=2$, $R\ge40$ & $g=2$, $R\ge80$ & $g=4$, $R\ge40$ & $g=4$, $R\ge80$\\
\midrule
powers to $R^{-3}$ & $0.06289$ & $0.06300$ & $0.06259$ & $0.06274$\\
with $R^{-1}\log R$, powers to $R^{-3}$ & $0.06326$ & $0.06332$ & $0.06312$ & $0.06320$\\
with $R^{-1}\log R$ and $R^{-2}\log R$ & $0.06329$ & $0.06336$ & $0.06316$ & $0.06324$\\
\bottomrule
\end{tabular}
\caption{The shell constant $\sF=-\beta/2$ of the free massless scalar in
$d=3$ from the radial lattice, for two gaps and two fitting windows. The
three-sphere value is $F_{S^3}=0.06381$.}
\label{tab:scalar}
\end{table}

All fits that include the logarithmic correction give
$0.0629\le\sF\le0.0634$, and the estimates increase monotonically as the
window moves to larger $R$ and as the gap decreases. We quote
$\sF=0.0633\pm0.0006$, which agrees with $F_{S^3}=0.06381$ to within
$1\%$, with the remaining drift in the direction of $F_{S^3}$. A first run
with gaps $g=2,3,4,6,8$ and $R\le121.5$ shows the same pattern. This is
numerical evidence that $\sF=F_{S^3}$ for the free scalar, the base case
that Open problem~\ref{prob:basecase} asks for; it is not a proof. By
Corollary~\ref{cor:F-index} it would fix $\sF$ for all orbifolds and
tensor products of free scalars.

\FloatBarrier
\section{Conjectures, open problems and outlook}
\label{sec:conjectures}

\subsection{Positivity in the entropic proofs}

The positivity used in the formal entropic proofs is strong subadditivity
of entanglement entropy~\cite{Casini:2004bjb,Casini:2012pa,Casini:2016ifg}.
In the rigorous statements of this paper it is the monotonicity of
relative entropy, through increasing differences, and, for null cuts, the
positivity $P\ge0$ of the null translation generator, through the
Ceyhan--Faulkner theorem. The regulator of this paper, as of the
companion paper and of~\cite{CHMY:2015}, is the gap between the regions
whose mutual information is taken.

\subsection{Conjecture}

\begin{conj}[Finite split energy in $d$ dimensions] \tagC
\label{conj:split-energy-d}
Under Hypotheses~\ref{hyp:net} and~\ref{hyp:split}, for every probe $Y$ of
$R_0$ there are a diamond $\hat D$ with $\bar Y\subset\hat D$,
$\bar{\hat D}\subset R_0$, and a type I factor
$\cA(Y)\subset\cN\subset\cA(\hat D)$ such that the canonical split state
$\omega_\cN\otimes\omega_{\cN'}$ has finite averaged null energy.
\end{conj}

By input~(b) of Section~\ref{subsec:inputs}, the conjecture implies
Hypothesis~\ref{hyp:energy} and makes Theorem~\ref{thm:cut-qnec}
unconditional. It is the $d$-dimensional form of Conjecture~10.1
of~\cite{Rashkov:2026a}. The first test is the free massless fermion or
scalar, where the canonical type I factor of Doplicher and
Longo~\cite{Doplicher:1984} and the null energy can be computed; by
Proposition~\ref{prop:energy-stable} the conjecture for a free field
implies it for its tensor products (Section~\ref{subsec:split-energy}).

\subsection{Open problems}

The corner step of Open problem~\ref{prob:corner} is not needed
(Corollary~\ref{cor:band}). It is replaced by Open
problem~\ref{prob:potential}, which is the step that separates the
rigorous core of Sections~\ref{sec:cuts} and~\ref{sec:sectors} from
rigorous entropic $F$- and $a$-theorems. The others are as follows.

\begin{prob}[Null-plane deformations] \tagC
Prove Hypothesis~\ref{hyp:NP} for interacting theories, or find a
substitute that gives Proposition~\ref{prop:local}. For the free scalar
field the modular structure of null cuts is known~\cite{MTW:2022}.
\end{prob}

\begin{prob}[A base case in $d\ge3$] \tagC
\label{prob:basecase}
Compute $\sF$ for a free field in $d=3$, or $\sS$ for a free field in
$d=4$, rigorously, in the way Longo and Xu computed the chiral free
fermion~\cite{LongoXu:2018}. Together with Corollary~\ref{cor:F-index},
this would determine the fixed-point values for all orbifolds and tensor
products of the free field. Section~\ref{subsec:scalar} gives a numerical
determination for the scalar.
\end{prob}

\begin{prob}[Which quantity decreases] \tagC
Determine whether $\sF$ of the local net coincides with $F_{S^3}$ for
theories without superselection sectors, and formulate the entropic
$F$- and $a$-theorems for theories with superselection sectors or
generalised symmetries, where $\sF$ and $F_{S^3}$, or $\sS$ and $-4a$,
differ (Remarks~\ref{rem:whichF} and~\ref{rem:maxwell}). Section~\ref{sec:whichF}
shows that the sector fluxes determine only differences of the
$F$-function, so that this is a question of normalisation at the fixed
points.
\end{prob}

\begin{prob}[Higher dimensions] \tagC
For $d\ge5$ the universal terms of Section~\ref{subsec:universal} exist,
but no entropic monotonicity argument is known. By
Corollary~\ref{cor:dims}(d), the lattice form of the Casini--Huerta
argument constrains only the coefficient of $\rho^{d-4}$, as observed
in~\cite[Sec.~V]{Casini:2016ifg}. Determine whether another family of
cuts, or another functional, reaches the universal terms.
\end{prob}

\subsection{Relation to the companion paper}

The companion paper~\cite{Rashkov:2026a} proves the monotonicity of the
entropic $c$-function in $d=2$ in three ways, through increasing
differences, kinematically through boost covariance and the nesting of
probe regions, and through null energy, and determines its fixed-point
values for a large class of theories. The present paper shows that in
$d\ge3$ the first proof becomes the sector construction, whose remaining
input, after the crossings are removed (Section~\ref{sec:lattice}), is a
potential for the sector fluxes that is continuous at round cuts (Open
problem~\ref{prob:potential}); that the kinematic route gives the
derivative of the sector flux but not its monotonicity
(Remark~\ref{rem:kinematic-sector}); that the energy route applies to null cuts
but not to the round spheres of the $F$- and $a$-theorems; and that the
fixed-point method extends to the logarithmic coefficient in even
dimensions but not to $F$.

\acknowledgments

I am grateful to Jonah Kudler-Flam for discussions and for sharing the
manuscript~\cite{KudlerFlam:2026} prior to publication. This work was
supported in part by Bulgarian NSF grant KP-06-H88/3 and Sofia
University Grant 80-10-54/2026.
\appendix
\section{Checks}
\label{app:checks}

The scripts named below are provided as ancillary files of the arXiv
version. The script \texttt{p2\_checks.py} verifies the following; all
checks pass.
\begin{enumerate}[label=(\arabic*)]
\item Lemma~\ref{lem:cut}(a) in $d=3$ for a cut built from Gaussian bumps:
points with $u>\hat\gamma_v(y)$ are spacelike to sampled points of
$\Sigma_\gamma$ and $\bar R_0$ (no violations in $1.8\times10^5$ tests), and
points with $u<\hat\gamma_v(y)$ are timelike to the maximiser; the
covariance of Lemma~\ref{lem:cut}(c) holds to $10^{-15}$.
\item Lemma~\ref{lem:cone}(a) symbolically: the induced metric on a cone
cut is $\lambda^2d\theta^2$ in $d=3$ and $\lambda^2(d\theta^2+\sin^2\theta\,d\phi^2)$
in $d=4$; on a null-plane cut it is $|dy|^2$.
\item Lemma~\ref{lem:cone}(c) symbolically: in $d=3$ a translation keeping
three generators on the cone is zero; in $d=2$ null translations along
the generator survive.
\item Lemma~\ref{lem:sector}(b),(c) in $d=3$: the formula for
$\mathrm{cap}^+(p)$ agrees with a brute-force test on $2000$ random points
and directions, and $1.6\times10^5$ pairs of points from regions over
disjoint sectors are spacelike (minimum interval $0.044$).
\item Lemma~\ref{lem:cone}(b) and Proposition~\ref{prop:cross}: boosts of
the round cut lie on the cone with
$\lambda=R/(\cosh\eta-\sinh\eta\cos\phi)$, and two rotated copies cross at
exactly two angles.
\item Remark~\ref{rem:fd}: on $400$ random five-qubit states, the nested
increasing-differences combination is non-negative, while the crossing
combination takes both signs (range $[-0.50,0.62]$).
\item Remark~\ref{rem:strip}: the per-area wedge $c$-function at a fixed
point is $3(d-2)\kappa_d\,r^{-(d-2)}$, symbolically.
\item Section~\ref{sec:fixed}: the free-field values of $F$; the orbifold
shift $\tfrac12\log|G|$ lies in $[0,\log|G|]$; the Maxwell coefficients
$16/45$ and $31/45$ correspond to $a=32/360$ and $a=62/360$.
\item Proposition~\ref{prop:balls}: the flow on the time axis solves
$\dot t=\frac\pi R(R^2-t^2)$ and moves the tips of $D_{R_1}$ out of
$D_{R_1}$ for both signs of $s$; the difference of the modular generators
of concentric diamonds is elliptic (negative discriminant
$-4\pi^2(R_2-R_1)^2/(R_1R_2)$), and for diamonds sharing a tip it is
parabolic.
\item Proposition~\ref{prop:degenerate}, illustrated with the chiral free
fermion (Longo--Xu formula): the nested flux is negative and tends to $0$
for distant probes, the reversed flux grows without bound as the probe
approaches the larger interval, and the nested flux decreases when the
probe is enlarged.
\item Proposition~\ref{prop:derivative}, symbolically.
\item Proposition~\ref{prop:no-expectation} in two qubits: an
$\omega$-preserving bimodular expectation onto one factor would force
$\rho=\rho_A\otimes\rho_B$, which fails for random states.
\end{enumerate}

The script \texttt{p2\_lattice\_checks.py} verifies the statements of
Section~\ref{sec:lattice} (23 checks, all pass).
\begin{enumerate}[label=(\arabic*),resume]
\item Lemma~\ref{lem:sorting}: odd--even transposition networks output the
pointwise order statistics, and for the submodular test functional
$\sum K_{ab}\cosh(x_a-x_b)-e^{-w\cdot x}$ the inequality~\eqref{eq:sorting}
holds on $200$ random families of up to $8$ functions.
\item Lemma~\ref{lem:boosted}: $\mathbb E_d[h_\eta^{d-2}]=1$ for $d=3,\dots,7$;
the coefficients $-(d-3)/(2(d-1))$ and $1/(d-1)$; $\mathbb E_4[h_\eta]=\eta/\sinh\eta$.
The order statistics of $N$ boosted cuts converge uniformly to round cuts
at the quantile radii, with errors $0.13,0.034,0.0085,0.0021$ for
$N=16,64,256,1024$ in $d=3$ and $0.28,0.13,0.054,0.023$ for
$N=32,128,512,2048$ in $d=4$ ($\eta=0.8$).
\item Theorem~\ref{thm:concavity}: functions concave in $v=\rho^{d-2}$ satisfy
\eqref{eq:averaging} at finite $\eta$ for $d=3,4,5$, functions convex in $v$
violate it, and in $d=2$ the inequality is midpoint concavity in $\log\rho$.
\item Corollary~\ref{cor:dims} and Remark~\ref{rem:markov-sub}: in $d=3$,
$\rho s''=0$ for $s=\mu\rho-F$; in $d=4$, $\rho s''-s'=8a/\rho$ for
$s=c\rho^2-4a\log\rho$, and the finite-$\eta$ defect is
$-4a(\eta\coth\eta-1)$; three-point concavity gives $\Delta a\le0$, and the
second $v$-derivative of $v^{1/3}$ is $-\frac29v^{-5/3}$.
\item Proposition~\ref{prop:local-val}: $\lambda^{d-2}$ and constants are
the only tested zeroth-order invariants ($\log\lambda$, $\lambda^{d-1}$
fail); $\int[\tau+\frac12|\nabla\tau|^2]$ is boost invariant in $d=4$ while
$\int\tau$ is not; the curvature valuation is boost invariant in $d=5$; the
mean of $|\nabla\log\lambda^{(k)}|^2$ is $0.73,0.72,0.64$ for
$N=64,256,1024$.
\item Theorem~\ref{thm:nocorners}: for six boosted cuts with $\eta=0.6$, on a
grid of $4000$ points in $d=3$ and $400\times800$ points in $d=4$, all $15$
comparators of the odd--even network act on crossing pairs before the
perturbation (14 in $d=4$) and none after it, with $\sup|Q-\mathrm{id}|=0.004$
and $0.07$; a map $Q$ independent of $\Omega$ leaves $14$ crossing
comparators in $d=4$.
\end{enumerate}

The script \texttt{p2\_holo.py} carries out the holographic computations of
Section~\ref{subsec:holo} (11 checks, all pass), and \texttt{p2\_scalar.py},
\texttt{p2\_scalar\_big.py} and \texttt{p2\_scalar\_fit.py} the lattice
computation of Section~\ref{subsec:scalar}.


\begin{thebibliography}{99}\small

\bibitem{Rashkov:2026a}
R.~C.~Rashkov, ``The entropic $c$-theorem from modular theory:
Connes--Radon--Nikodym cocycles, null energy and the central charge at
fixed points in $d=2$,'' arXiv:2611.24396, revised version. Theorem
numbers refer to this version.

\bibitem{Rashkov:2026wmw}
R.~C.~Rashkov, ``Cohomological aspects of entanglement entropy: from
information theory to noncommutative geometry,'' arXiv:2609.17195
[math-ph], revised version.

\bibitem{KudlerFlam:2026}
J.~Kudler-Flam, ``Proof of the entropic $c$-theorem,'' arXiv:2610.40874
[hep-th].

\bibitem{Zamolodchikov:1986}
A.~B.~Zamolodchikov, ``Irreversibility of the flux of the renormalization
group in a 2D field theory,'' JETP Lett.\ \textbf{43} (1986) 730.

\bibitem{Cardy:1988}
J.~L.~Cardy, ``Is there a $c$-theorem in four dimensions?,'' Phys.\
Lett.\ B \textbf{215} (1988) 749.

\bibitem{Komargodski:2011vj}
Z.~Komargodski and A.~Schwimmer, ``On renormalization group flows in four
dimensions,'' JHEP \textbf{12} (2011) 099 [arXiv:1107.3987].

\bibitem{Jafferis:2011}
D.~L.~Jafferis, I.~R.~Klebanov, S.~S.~Pufu and B.~R.~Safdi, ``Towards the
$F$-theorem: $\mathcal N=2$ field theories on the three-sphere,'' JHEP
\textbf{06} (2011) 102 [arXiv:1103.1181].

\bibitem{KPS:2011}
I.~R.~Klebanov, S.~S.~Pufu and B.~R.~Safdi, ``$F$-theorem without
supersymmetry,'' JHEP \textbf{10} (2011) 038 [arXiv:1105.4598].

\bibitem{GiombiKlebanov:2015}
S.~Giombi and I.~R.~Klebanov, ``Interpolating between $a$ and $F$,''
JHEP \textbf{03} (2015) 117 [arXiv:1409.1937].

\bibitem{Casini:2004bjb}
H.~Casini and M.~Huerta, ``A finite entanglement entropy and the
$c$-theorem,'' Phys.\ Lett.\ B \textbf{600} (2004) 142
[hep-th/0405111].

\bibitem{Casini:2007jz}
H.~Casini and M.~Huerta, ``A $c$-theorem for the entanglement entropy,''
J.\ Phys.\ A \textbf{40} (2007) 7031 [cond-mat/0610375].

\bibitem{Casini:2012pa}
H.~Casini and M.~Huerta, ``On the RG running of the entanglement entropy
of a circle,'' Phys.\ Rev.\ D \textbf{85} (2012) 125016
[arXiv:1202.5650].

\bibitem{CHMY:2015}
H.~Casini, M.~Huerta, R.~C.~Myers and A.~Yale, ``Mutual information and
the $F$-theorem,'' JHEP \textbf{10} (2015) 003 [arXiv:1506.06195].

\bibitem{Casini:2016ifg}
H.~Casini, E.~Test\'e and G.~Torroba, ``Markov property of the conformal
field theory vacuum and the $a$ theorem,'' Phys.\ Rev.\ Lett.\
\textbf{118} (2017) 261602 [arXiv:1704.01870].

\bibitem{CTT:null}
H.~Casini, E.~Test\'e and G.~Torroba, ``Modular Hamiltonians on the null
plane and the Markov property of the vacuum state,'' J.\ Phys.\ A
\textbf{50} (2017) 364001 [arXiv:1703.10656].

\bibitem{CTT:all}
H.~Casini, E.~Test\'e and G.~Torroba, ``All the entropies on the
light-cone,'' JHEP \textbf{05} (2018) 166 [arXiv:1802.04278].

\bibitem{CTT:MI}
H.~Casini, E.~Test\'e and G.~Torroba, ``Mutual information
superadditivity and unitarity bounds,'' JHEP \textbf{09} (2021) 046
[arXiv:2103.15847].

\bibitem{Casini:2011cmp}
H.~Casini, M.~Huerta and R.~C.~Myers, ``Towards a derivation of
holographic entanglement entropy,'' JHEP \textbf{05} (2011) 036
[arXiv:1102.0440].

\bibitem{Myers:2010}
R.~C.~Myers and A.~Sinha, ``Holographic $c$-theorems in arbitrary
dimensions,'' JHEP \textbf{01} (2011) 125 [arXiv:1011.5819].

\bibitem{Solodukhin:2008}
S.~N.~Solodukhin, ``Entanglement entropy, conformal invariance and
extrinsic geometry,'' Phys.\ Lett.\ B \textbf{665} (2008) 305
[arXiv:0802.3117].

\bibitem{CH:Maxwell}
H.~Casini and M.~Huerta, ``Entanglement entropy of a Maxwell field on the
sphere,'' Phys.\ Rev.\ D \textbf{93} (2016) 105031 [arXiv:1512.06182].

\bibitem{CHMP:Maxwell}
H.~Casini, M.~Huerta, J.~M.~Mag\'an and D.~Pontello, ``On the logarithmic
coefficient of the entanglement entropy of a Maxwell field,'' Phys.\ Rev.\
D \textbf{101} (2020) 065020 [arXiv:1911.00529].

\bibitem{CHMP:SS}
H.~Casini, M.~Huerta, J.~M.~Mag\'an and D.~Pontello, ``Entanglement
entropy and superselection sectors. Part I. Global symmetries,'' JHEP
\textbf{02} (2020) 014 [arXiv:1905.10487].

\bibitem{CF:2018}
F.~Ceyhan and T.~Faulkner, ``Recovering the QNEC from the ANEC,''
Commun.\ Math.\ Phys.\ \textbf{377} (2020) 999 [arXiv:1812.04683].

\bibitem{MTW:2022}
V.~Morinelli, Y.~Tanimoto and B.~Wegener, ``Modular operator for null
plane algebras in free fields,'' Commun.\ Math.\ Phys.\ \textbf{395}
(2022) 331 [arXiv:2107.00039].

\bibitem{LongoMorsella:2026}
R.~Longo and G.~Morsella, ``Bekenstein's bound for wave packets,''
arXiv:2602.03606 [math-ph].

\bibitem{LongoXu:2018}
R.~Longo and F.~Xu, ``Relative entropy in CFT,'' Adv.\ Math.\
\textbf{337} (2018) 139 [arXiv:1712.07283].

\bibitem{Borchers:1992}
H.-J.~Borchers, ``The CPT-theorem in two-dimensional theories of local
observables,'' Commun.\ Math.\ Phys.\ \textbf{143} (1992) 315.

\bibitem{Wiesbrock:1993}
H.-W.~Wiesbrock, ``Half-sided modular inclusions of von Neumann
algebras,'' Commun.\ Math.\ Phys.\ \textbf{157} (1993) 83; Erratum:
\textbf{184} (1997) 683.

\bibitem{HislopLongo:1982}
P.~D.~Hislop and R.~Longo, ``Modular structure of the local algebras
associated with the free massless scalar field theory,'' Commun.\ Math.\
Phys.\ \textbf{84} (1982) 71.

\bibitem{BGL:1993}
R.~Brunetti, D.~Guido and R.~Longo, ``Modular structure and duality in
conformal quantum field theory,'' Commun.\ Math.\ Phys.\ \textbf{156}
(1993) 201.

\bibitem{Doplicher:1984}
S.~Doplicher and R.~Longo, ``Standard and split inclusions of von
Neumann algebras,'' Invent.\ Math.\ \textbf{75} (1984) 493.

\bibitem{Buchholz:1990}
D.~Buchholz, C.~D'Antoni and R.~Longo, ``Nuclear maps and modular
structures I: general properties,'' J.\ Funct.\ Anal.\ \textbf{88}
(1990) 233.

\bibitem{Araki:1976}
H.~Araki, ``Relative entropy of states of von Neumann algebras,'' Publ.\
RIMS \textbf{11} (1976) 809.

\bibitem{Uhlmann:1977}
A.~Uhlmann, ``Relative entropy and the Wigner--Yanase--Dyson--Lieb
concavity in an interpolation theory,'' Commun.\ Math.\ Phys.\
\textbf{54} (1977) 21.

\bibitem{Petz:1986b}
D.~Petz, ``Sufficient subalgebras and the relative entropy of states of a
von Neumann algebra,'' Commun.\ Math.\ Phys.\ \textbf{105} (1986) 123.

\bibitem{LiuMezei:2012}
H.~Liu and M.~Mezei, ``A refinement of entanglement entropy and the
number of degrees of freedom,'' JHEP \textbf{04} (2013) 162
[arXiv:1202.2070].

\bibitem{RyuTakayanagi:2006}
S.~Ryu and T.~Takayanagi, ``Holographic derivation of entanglement entropy
from AdS/CFT,'' Phys.\ Rev.\ Lett.\ \textbf{96} (2006) 181602
[hep-th/0603001].

\bibitem{HeadrickTakayanagi:2007}
M.~Headrick and T.~Takayanagi, ``A holographic proof of the strong
subadditivity of entanglement entropy,'' Phys.\ Rev.\ D \textbf{76}
(2007) 106013 [arXiv:0704.3719].

\bibitem{Wall:2012uf}
A.~C.~Wall, ``Maximin surfaces, and the strong subadditivity of the
covariant holographic entanglement entropy,'' Class.\ Quant.\ Grav.\
\textbf{31} (2014) 225007 [arXiv:1211.3494].

\bibitem{CasiniHuerta:2009rev}
H.~Casini and M.~Huerta, ``Entanglement entropy in free quantum field
theory,'' J.\ Phys.\ A \textbf{42} (2009) 504007 [arXiv:0905.2562].

\bibitem{Srednicki:1993}
M.~Srednicki, ``Entropy and area,'' Phys.\ Rev.\ Lett.\ \textbf{71}
(1993) 666 [hep-th/9303048].

\bibitem{Witten:1989}
E.~Witten, ``Quantum field theory and the Jones polynomial,'' Commun.\
Math.\ Phys.\ \textbf{121} (1989) 351.

\bibitem{KitaevPreskill:2006}
A.~Kitaev and J.~Preskill, ``Topological entanglement entropy,'' Phys.\
Rev.\ Lett.\ \textbf{96} (2006) 110404 [hep-th/0510092].

\bibitem{LevinWen:2006}
M.~Levin and X.-G.~Wen, ``Detecting topological order in a ground state
wave function,'' Phys.\ Rev.\ Lett.\ \textbf{96} (2006) 110405
[cond-mat/0510613].

\bibitem{Grover:2014}
T.~Grover, ``Entanglement monotonicity and the stability of gauge theories
in three spacetime dimensions,'' Phys.\ Rev.\ Lett.\ \textbf{112} (2014)
151601 [arXiv:1211.1392].

\bibitem{Buchholz:1974}
D.~Buchholz, ``Product states for local algebras,'' Commun.\ Math.\ Phys.\
\textbf{36} (1974) 287.

\bibitem{DAntoniLongo:1983}
C.~D'Antoni and R.~Longo, ``Interpolation by type I factors and the flip
automorphism,'' J.\ Funct.\ Anal.\ \textbf{51} (1983) 361.

\end{thebibliography}
\end{document}